\documentclass[preprint,12pt]{elsarticle}
\usepackage[margin=20mm]{geometry}
\biboptions{sort&compress}
\usepackage[T1]{fontenc}
\usepackage{ragged2e}
\usepackage{amsmath,amssymb,amsfonts,mathtools,bm}
\usepackage{amsthm}
\usepackage{xfrac}
\usepackage{mathrsfs}
\usepackage{dsfont}
\usepackage{dashbox}
\usepackage{anyfontsize}
\usepackage{graphicx}
\usepackage{xcolor}
    \definecolor{notecolor}{HTML}{300d66}
    \definecolor{tmpcolor}{HTML}{AA0033}
\usepackage[colorlinks=true]{hyperref}
\usepackage{comment}
\usepackage{refcount}
\newtheorem{theorem}{Theorem}
\newtheorem{lemma}[theorem]{Lemma}
\newtheorem{proposition}[theorem]{Proposition}
\newtheorem{corollary}[theorem]{Corollary}
\theoremstyle{definition}

\theoremstyle{remark}
\newtheorem{remark}[theorem]{Remark}

\newcommand{\appref}[1]{\hyperref[#1]{Appendix~\ref*{#1}}}
\newcommand{\secref}[1]{\hyperref[#1]{Section~\ref*{#1}}}
\newcommand{\subsecref}[1]{\hyperref[#1]{Section~\ref*{#1}}}

\newcommand{\bigO}{\mathcal{O}}

\newcommand{\pf}{\operatorname{pf}\mkern-1.7mu}

\DeclareMathOperator{\diag}{diag}

\DeclareMathOperator{\Tr}{Tr}

\DeclareMathOperator{\Span}{span}

\newcommand{\mi}{\mathrm{i}}

\newcommand{\ba}{\begin{eqnarray}}
\newcommand{\ea}{\end{eqnarray}}
\usepackage[normalem]{ulem}
\usepackage{xcolor}
\newcommand\redsout{\bgroup\markoverwith
  {\textcolor{red}{\rule[.5ex]{2pt}{0.4pt}}}\ULon}
\hypersetup{
    linkcolor=blue,
    citecolor=blue,
    urlcolor=blue
}

\begin{document}

\begin{frontmatter}

\title{Bilinear Ernst equations: Projective structure and Pfaffian solutions}
\author[1]{A. R. Melikyan}
\ead{amelik@gmail.com}

\author[1]{A. Pinzul}
\ead{aleksandr.pinzul@gmail.com}

\affiliation[1]{
	organization={Instituto de Física, Centro Internacional de Física, \\ Universidade de Brasília},
	city={Brasília},
	state={DF},
	postcode={70910-900},
	country={Brazil}
}

\begin{abstract}
We prove that the Pfaffian solutions obtained in \cite{Melikyan2026pf} satisfy all four bilinear Ernst equations for arbitrary \(n\). The proof is based on an exact generating formula for Hirota derivatives of arbitrary order, derived using the Grassmann representation of these solutions. We also establish a local correspondence between projective Ernst fields satisfying a differential compatibility condition and their bilinear lifts.
\end{abstract}
\end{frontmatter}

\tableofcontents
\section{Introduction}
\label{sec:intro}

The Ernst equation, which governs stationary axisymmetric vacuum gravitational fields in general relativity, has a rich integrable structure that has been extensively studied using various methods of soliton theory \cite{Belinski:2001wj,Korotkin:2023fl}. Exact solutions of the Ernst equation admit various determinant \cite{Yamazaki:1977xd,Hori:1978ie,Vein:1983if,Melikyan:2025ej} and Pfaffian \cite{Melikyan2026pf} representations. In this paper, we investigate the bilinear equations introduced by Nakamura and Ohta \cite{Nakamura:1991sv}. The bilinear formulation imposes additional constraints on the individual polynomials defining the Ernst potential, rather than only on their ratio. Writing the Ernst potential as \(\xi_{n}=\overline{A}/B\), the four bilinear equations take the form:
\begin{align}
D_{x}(\overline{A}\cdot B-A\cdot\overline{B}) &= 0,\label{intro:bilinear_1}\\
D_{y}(\overline{A}\cdot B+A\cdot\overline{B}) &= 0,\label{intro:bilinear_2}\\
\mathcal{L}_{n}(A\cdot B) &= 0,\label{intro:bilinear_3}\\
\mathcal{L}_{n}(\overline{A}\cdot A+\overline{B}\cdot B) &= 0,\label{intro:bilinear_4}
\end{align}
where \(D_{x},D_{y}\) are the Hirota derivatives,
\begin{equation}
D_{z}^{k}(f\cdot g)=\left.(\partial_{z}-\partial_{z'})^{k}f(z)g(z')\right|_{z'=z},
\end{equation}
and \(\mathcal{L}_{n}\) is the second-order bilinear operator:
\begin{equation}
\mathcal{L}_{n}=(x^{2}-1)D_{x}^{2}+(y^{2}-1)D_{y}^{2}+2x\partial_{x}+2y\partial_{y}-2n^{2}.
\label{intro:operator_Ln}
\end{equation}
The ordinary derivatives in \eqref{intro:operator_Ln} act on the product of the two functions.

As shown in \cite{Nakamura:1991sv}, the bilinear equations \eqref{intro:bilinear_1}-\eqref{intro:bilinear_4} imply the Ernst equation for \(\xi_{n}=\overline{A}/B\). The converse, however, does not hold in general. Indeed, multiplication of \(A\) and \(B\) by a common real function \(h(x,y)\) leaves the Ernst potential unchanged and preserves the first two bilinear equations. For the last two bilinear equations, however, we have the transformation formula:
\begin{equation}
\mathcal{L}_{n}(hf\cdot hg)=h^{2}\mathcal{L}_{n}(f\cdot g)+2h^{2}fg\left[\partial_{x}\big((x^{2}-1)\partial_{x}\log|h|\big)+\partial_{y}\big((y^{2}-1)\partial_{y}\log|h|\big)\right].
\label{intro:rescaling_Ln}
\end{equation}
Thus, unlike the first two bilinear equations, the last two are not invariant under a general common real rescaling of the polynomials defining the Ernst potential. This point is particularly relevant to the Yamazaki-Hori solutions \cite{Yamazaki:1977xd,Hori:1978ie}, whose original polynomials, as shown in \cite{Melikyan:2026ux}, have a nontrivial common factor. Although the Ernst potentials of this family were already known, the existence of representatives satisfying all four bilinear equations had not, to our knowledge, been established for arbitrary $n$. Section~\ref{sec:bil} explains the local compatibility conditions for such a lift and why the Ernst equation alone does not ensure its existence.

Another motivation for studying the bilinear equations comes from the connection between the Ernst equation and the two-dimensional Toda molecule, first conjectured by Nakamura \cite{Nakamura:1993ig}. The conjecture was proved by Fukuyama, Kamimura and Yu \cite{Fukuyama:1995cm} for the nonrotating Weyl case. Subsequently, Fukuyama and Koizumi \cite{Fukuyama:2011ma} established the conjectured relations at the highest and lowest orders in an expansion in the rotation parameter. More recently, Fukuyama \cite{Fukuyama:2026qe} investigated the determinant structure underlying the conjecture.

In our previous work \cite{Melikyan:2026ux}, we identified the greatest common divisor of the Yamazaki-Hori polynomials and subsequently obtained a Pfaffian representation of the reduced polynomials \cite{Melikyan2026pf}. This representation allowed us to prove Nakamura's conjecture \cite{Melikyan2026nc} by establishing the equivalence between the Pfaffian and Toda determinant representations. However, a direct derivation of the four bilinear equations \eqref{intro:bilinear_1}-\eqref{intro:bilinear_4} from the Pfaffian representation was still missing. The question of deriving the equations directly was raised in \cite{Melikyan2026nc}. The purpose of the present paper is to provide such a derivation. Although the reduced polynomials were originally obtained from the Yamazaki-Hori solution, our proof relies entirely on their Pfaffian representation and does not use the fact that they already give a solution of the Ernst equation.

More generally, we establish two generating bilinear identities from which the four equations \eqref{intro:bilinear_1}-\eqref{intro:bilinear_4} follow as particular cases. By expressing the Pfaffians as Grassmann integrals, we obtain an exact generating formula for the Hirota derivatives in terms of a finite displacement parameter \(h\). Although only the terms up to order \(h^{2}\) are needed for the present proof, this formula can be used to calculate Hirota derivatives of arbitrary order and investigate higher-order bilinear identities.

The paper is organized as follows. In Section~\ref{sec:bil}, we investigate the relation between the Ernst equation and the four bilinear equations. In Section~\ref{sec:mt}, we introduce the Pfaffian representation and state our main theorem. The Grassmann representation of the Pfaffians and the generating identities for the Hirota derivatives are derived in Sections~\ref{sec:grass} and~\ref{sec:gen}, respectively. The proof of the main theorem is given in Section~\ref{sec:proof_main}. The appendices contain the equivalence between different Pfaffian representations and the derivation of several identities used in the proof.

\section{Projective Ernst fields and their bilinear lifts}
\label{sec:bil}

The four equations in the introduction will be written with $g=\overline{A}$
and $f=B$. Thus $\xi=g/f$ wherever $f\ne0$. In this section we ask when
a given Ernst field $\xi$ admits a choice of $g,f$ satisfying all four
equations. The question is local and does not require $g,f$ to be polynomials. For the Yamazaki-Hori
family, the earlier identification of the Ernst potentials does not by itself
establish the simultaneous consistency of the four bilinear equations. The
criterion below separates the local lift question from the explicit
Pfaffian construction used later.

Set $z_x=x$, $z_y=y$ and $w_\mu=z_\mu^2-1$ for $\mu=x,y$.
We use subscripts for ordinary partial derivatives, for example
$a_\mu=\partial_\mu a$ and $a_{\mu\mu}=\partial_\mu^2a$.
In this notation the Hirota derivatives defined in the introduction are
\begin{align}
D_\mu(a\cdot b)&=a_\mu b-ab_\mu,\\
D_\mu^2(a\cdot b)&=a_{\mu\mu}b-2a_\mu b_\mu+ab_{\mu\mu}.
\label{bil:hirota_derivatives}
\end{align}
We write the four equations as
\begin{align}
D_x(g\cdot f-g^*\cdot f^*)&=0,\label{bil:bilinear_1}\\
D_y(g\cdot f+g^*\cdot f^*)&=0,\label{bil:bilinear_2}\\
\mathcal L_n(g^*\cdot f)&=0,\label{bil:bilinear_3}\\
\mathcal L_n(g^*\cdot g+f^*\cdot f)&=0.\label{bil:bilinear_4}
\end{align}
Here $*$ denotes complex conjugation and $\mathcal L_n$ is the bilinear
operator in \eqref{intro:operator_Ln}. For the Ernst equation we use
\begin{align}
\Delta_E&=\partial_x(w_x\partial_x)-\partial_y(w_y\partial_y),
\label{bil:ernst_operator}\\
(|\xi|^2-1)\Delta_E\xi&=2\xi^*
\bigl(w_x\xi_x^2-w_y\xi_y^2\bigr).
\label{bil:ernst_equation}
\end{align}
The $y$-term in $\Delta_E$ has the opposite sign to the corresponding
term in $\mathcal L_n$. We work locally in the physical prolate region
$x>1$, $|y|<1$.

\subsubsection*{The first pair restricts the projective field}

Write $g=\xi f$ and $f=R e^{\mi\theta}$, with $R>0$ and $\theta$ real.
Since
\begin{equation}
D_\mu(g\cdot f)=f^2\xi_\mu,
\label{bil:hirota_projective}
\end{equation}
the first pair is equivalent to
\begin{equation}
e^{4\mi\theta}\xi_x=\xi_x^*,\qquad
e^{4\mi\theta}\xi_y=-\xi_y^*.
\label{bil:phase_conditions}
\end{equation}
Eliminating $\theta$ gives
\begin{equation}
\operatorname{Re}(\xi_x^*\xi_y)=0.
\label{bil:compatibility}
\end{equation}
Conversely, on a patch where $\xi_x\ne0$, this condition allows a local
choice of $e^{4\mi\theta}=\xi_x^*/\xi_x$, and the second equation in
\eqref{bil:phase_conditions} then follows. The phase is determined up to
$\theta\mapsto\theta+k\pi/2$ for an integer $k$, while $R$ remains free.

The compatibility condition is an additional restriction on an Ernst field.
For example, let $\xi=\tanh(cxy)$ with real $c\ne0$. The function $cxy$
is $\Delta_E$-harmonic, and substitution shows that $\xi$ satisfies
\eqref{bil:ernst_equation}. Yet
\begin{equation}
\operatorname{Re}(\xi_x^*\xi_y)=c^2xy\,\operatorname{sech}^4(cxy),
\label{bil:example_compatibility}
\end{equation}
which is generically nonzero. This Ernst field therefore has no lift
satisfying the first pair on such a patch.

\subsubsection*{Imposing the first equation of the second pair}

Introduce the ordinary differential operator
\begin{equation}
\mathcal L_0=\sum_{\mu=x,y}\partial_\mu(w_\mu\partial_\mu).
\label{bil:operator_L0}
\end{equation}
Expanding the Hirota derivatives in \eqref{intro:operator_Ln} gives
\begin{equation}
\mathcal L_n(a\cdot b)=\mathcal L_0(ab)
-4\sum_{\mu=x,y}w_\mu a_\mu b_\mu-2n^2ab.
\label{bil:operator_Fn_expansion}
\end{equation}
For a common real rescaling, the product rule yields
\begin{equation}
\mathcal L_n(g^*\cdot f)=R^2\left[
\mathcal L_n(\widehat g^*\cdot\widehat f)
+2\widehat g^*\widehat f\,\mathcal L_0(\log R)\right],
\label{bil:rescaling_Fn}
\end{equation}
where $\widehat f=e^{\mi\theta}$ and $\widehat g=\xi e^{\mi\theta}$.
This is the rescaling formula from the introduction applied to $\widehat g^*,\widehat f$.

On a patch where $\xi\ne0$, write
\begin{equation}
\xi=r e^{\mi\phi},\qquad \alpha=\log r,\qquad u=\log R,
\qquad \langle a,b\rangle_w=\sum_{\mu=x,y}w_\mu a_\mu b_\mu.
\label{bil:amplitude_phase}
\end{equation}
By \eqref{bil:operator_Fn_expansion}, the quantity
\begin{align}
Q&:=\frac{\mathcal L_n(\widehat g^*\cdot\widehat f)}
{\widehat g^*\widehat f}\nonumber\\
&=\frac{\mathcal L_0\xi^*}{\xi^*}-2n^2
-4\langle\theta,\theta+\phi\rangle_w
-4\mi\langle\theta,\alpha\rangle_w
\label{bil:definition_Q}
\end{align}
is not manifestly real. We now show that it is real when
\eqref{bil:ernst_equation} and \eqref{bil:compatibility} hold.

For a constant real $\beta$, the transformation
$\xi\mapsto e^{\mi\beta}\xi$, $\theta\mapsto\theta-\beta/2$
preserves the bilinear equations and $Q$. At any chosen point with
$\xi_x\ne0$, use such a constant phase rotation to arrange
\begin{equation}
\xi_x=A,\qquad \xi_y=\mi tA,\qquad A,t\in\mathbb R,\quad A\ne0.
\label{bil:phase_frame}
\end{equation}
The second equality follows from \eqref{bil:compatibility}. Put
$X=\xi_{xx}$, $Y=\xi_{xy}$ and $Z=\xi_{yy}$. Differentiating
\eqref{bil:phase_conditions} and \eqref{bil:compatibility} before
evaluating at the chosen point gives
\begin{align}
\operatorname{Re}Y&=-t\operatorname{Im}X, &
\operatorname{Re}Z&=-t\operatorname{Im}Y,
\label{bil:frame_compatibility}\\
\theta_x&=-\frac{\operatorname{Im}X}{2A}, &
\theta_y&=-\frac{\operatorname{Im}Y}{2A}.
\label{bil:phase_derivatives}
\end{align}
Consequently, at that point,
\begin{equation}
\mathcal L_0\xi^*-4\mi\sum_{\mu=x,y}w_\mu\theta_\mu\xi_\mu^*
=\Delta_E\xi.
\label{bil:frame_identity}
\end{equation}
The Ernst equation in the same frame gives
\begin{equation}
\frac{\Delta_E\xi}{\xi^*}
=\frac{2A^2(w_x+w_y t^2)}{|\xi|^2-1}\in\mathbb R
\label{bil:ernst_reality}
\end{equation}
where $|\xi|^2\ne1$. Equations \eqref{bil:definition_Q} and
\eqref{bil:frame_identity} give $Q=\Delta_E\xi/\xi^*-2n^2
-4\langle\theta,\theta\rangle_w$ in this frame. Hence $Q$ is real
at the chosen point, and its invariance under constant phase rotations
establishes reality throughout the patch.

It follows from \eqref{bil:rescaling_Fn} that the third bilinear equation
is equivalent to the real linear equation
\begin{equation}
\mathcal L_0u=-\tfrac12 Q.
\label{bil:amplitude_equation}
\end{equation}
The principal part of $\mathcal L_0$ is hyperbolic in the stated
physical region. Thus the equation has local solutions for suitable
Cauchy data, giving $R=e^u>0$. For later use, taking the real part of
\eqref{bil:definition_Q} gives
\begin{align}
\mathcal K&:=\operatorname{Re}\frac{\mathcal L_0\xi^*}{\xi^*}
=\mathcal L_0\alpha+\langle\alpha,\alpha\rangle_w
-\langle\phi,\phi\rangle_w,
\label{bil:definition_K}\\
\mathcal L_0u&=-\tfrac12\mathcal K+n^2
+2\langle\theta,\theta+\phi\rangle_w.
\label{bil:amplitude_equation_K}
\end{align}
For fixed $\xi$ and phase choice, the residual freedom is
$u\mapsto u+v$ with $\mathcal L_0v=0$.

\subsubsection*{The last equation follows}

For $h=S e^{\mi\psi}$ with $S>0$, \eqref{bil:operator_Fn_expansion} gives
\begin{equation}
\mathcal L_n(h^*\cdot h)=2S^2\left[
\mathcal L_0(\log S)-2\langle\psi,\psi\rangle_w-n^2\right].
\label{bil:diagonal_Fn}
\end{equation}
Apply this to $g=rR e^{\mi(\theta+\phi)}$ and $f=R e^{\mi\theta}$.
Using \eqref{bil:definition_K} and \eqref{bil:amplitude_equation_K},
we obtain
\begin{align}
\frac{\mathcal L_n(g^*\cdot g+f^*\cdot f)}{2R^2}
&=\tfrac12(r^2-1)\operatorname{Re}\frac{\mathcal L_0\xi}{\xi}
-\sum_{\mu=x,y}w_\mu|\xi_\mu|^2\nonumber\\
&\quad+2(1-r^2)\langle\theta,\phi\rangle_w.
\label{bil:bilinear_4_expansion}
\end{align}
In the frame \eqref{bil:phase_frame}, the conjugate of
\eqref{bil:frame_identity}, divided by $\xi$ and taken in real part, gives
\begin{equation}
\operatorname{Re}\frac{\mathcal L_0\xi}{\xi}
=\operatorname{Re}\frac{\Delta_E\xi^*}{\xi}
+4\langle\theta,\phi\rangle_w.
\label{bil:conjugate_frame_identity}
\end{equation}
The conjugate of the Ernst equation gives
\begin{equation}
\tfrac12(r^2-1)\operatorname{Re}\frac{\Delta_E\xi^*}{\xi}
=\operatorname{Re}(w_x\xi_x^2-w_y\xi_y^2).
\label{bil:conjugate_ernst}
\end{equation}
Substitution in \eqref{bil:bilinear_4_expansion} cancels the phase terms:
\begin{equation}
\frac{\mathcal L_n(g^*\cdot g+f^*\cdot f)}{2R^2}
=\operatorname{Re}(w_x\xi_x^2-w_y\xi_y^2)
-\sum_{\mu=x,y}w_\mu|\xi_\mu|^2.
\label{bil:bilinear_4_reduction}
\end{equation}
Both terms on the right equal $A^2(w_x+w_y t^2)$ in the chosen frame.
Thus the fourth equation follows.

\begin{theorem}[Local lift correspondence]
\label{bil:theorem_local_lift}
Let $\xi$ be a smooth Ernst field on a patch of the physical prolate
region with $\xi\ne0$, $\xi_x\ne0$ and $|\xi|^2\ne1$.
If \eqref{bil:compatibility} holds, then locally there are $R>0$ and
$\theta$ for which $f=R e^{\mi\theta}$ and $g=\xi f$ satisfy
\eqref{bil:bilinear_1}--\eqref{bil:bilinear_4}.
Conversely, a pair satisfying the four equations has a ratio satisfying
the Ernst equation and \eqref{bil:compatibility} on such a patch.
For fixed $\xi$, the freedom in the lift is
$R\mapsto R e^v$ with $\mathcal L_0v=0$ and
$\theta\mapsto\theta+k\pi/2$. Hence compatible Ernst fields correspond
locally to bilinear lifts modulo these freedoms.
\end{theorem}

\section{Main theorem}
\label{sec:mt}

In this section, we formulate the main theorem of the paper. We first introduce our notations and rewrite the Pfaffian solutions obtained in \cite{Melikyan2026pf} in a form more convenient for studying the bilinear equations. The equivalence between the two representations is established in \ref{app:pfaffian_correspondence}.

In what follows, \(n\) denotes a positive integer, \(x,y,\zeta\) are independent real variables, and \(p,q\in\mathbb{R}\) are constant parameters satisfying \(p^{2}+q^{2}=1\). We consider the polynomial space:
\begin{equation}
V_{n}=\Span\{z,z^{3},\ldots,z^{2n-1}\} \label{bil:polynomial_space}
\end{equation}
and the corresponding basis vector:
\begin{equation}
	U(z)=(z,z^{3},\ldots,z^{2n-1})^{T}. \label{bil:polynomial_basis}
\end{equation}
We also introduce the monomial vector and the diagonal degree matrix:
\begin{equation}
V(s)=(1,s,\ldots,s^{n-1})^{T},\qquad E=\diag(1,3,\ldots,2n-1),
\label{diff:matrix_E}
\end{equation}
so that \(U(z)=zV(z^{2})\) and \(U'(z)=EV(z^{2})\).
The antisymmetric form on \(V_{n}\) from which the Pfaffian solutions are constructed is represented by the \(n\times n\) matrix:
\begin{equation}
H(x,y;\zeta)=p^{2}\int_{\zeta}^{x}U'(t)\wedge U(t)\,dt+q^{2}\int_{\zeta}^{y}U'(t)\wedge U(t)\,dt+ipq\,U(x)\wedge U(y),
\label{bil:pairing_H}
\end{equation}
where \(u\wedge v:=uv^{T}-vu^{T}\) for two column vectors \(u,v\). Although the original Pfaffian solutions in \cite{Melikyan2026pf} correspond to \(\zeta=1\), here we keep \(\zeta\) arbitrary to make use of the homogeneity of the Pfaffians in \(x,y,\zeta\). Geometrically, this corresponds to using dimensionful prolate spheroidal coordinates, with \(\zeta\) being half the distance between the two foci.\footnote{The relation to the cylindrical Weyl coordinates \((\rho,z)\) is given by \(\rho=\zeta^{-1}\sqrt{(x^{2}-\zeta^{2})(\zeta^{2}-y^{2})}\) and \(z=xy/\zeta\), where \(\zeta>0\), \(x\geq\zeta\) and \(|y|\leq\zeta\).}

We also define the vectors:
\begin{equation}
r=pU(x)+iqU(y),\qquad w=\overline{r},\qquad I=U(\zeta).
\label{bil:vectors_r_w_I}
\end{equation}
Here \(H\in\mathbb{C}^{n\times n}\), \(r,w\in\mathbb{C}^{n\times 1}\) and \(I\in\mathbb{R}^{n\times 1}\). We denote the two scalar Pfaffians by \(A,B\), suppressing their dependence on \(n,x,y,\zeta,p,q\). They are given by:
\begin{equation}
\begin{array}{lll}
n=2m: & A=\pf H, & B=\pf \begin{pmatrix} H & r & I\\ -r^{T} & 0 & 0\\ -I^{T} & 0 & 0 \end{pmatrix}, \\[8pt]
n=2m+1: & A=\pf \begin{pmatrix} H & r\\ -r^{T} & 0 \end{pmatrix}, & B=\pf \begin{pmatrix} H & I\\ -I^{T} & 0 \end{pmatrix}.
\end{array}
\label{bil:AB}
\end{equation}
The Ernst potential is obtained by setting \(\zeta=1\)~\cite{Melikyan2026pf}:\footnote{Since all four equations are invariant under \(A\mapsto -A\), the factor \((-1)^{n-1}\) can be omitted when studying the bilinear equations, as it is done in the first two sections of the paper.}
\begin{equation}
\xi_{n}=(-1)^{n-1}\left.\frac{\overline{A}}{B}\right|_{\zeta=1}.
\label{bil:ernst_AB}
\end{equation}
To treat the four bilinear equations \eqref{intro:bilinear_1}-\eqref{intro:bilinear_4} simultaneously, we introduce the generating functions:
\begin{equation}
\mathcal{F}(\lambda)=\alpha B+\beta\overline{A},\qquad \mathcal{C}(\lambda)=\alpha\overline{B}+\beta A,
\label{bil:generating_functions}
\end{equation}
where \(\lambda=(\alpha,\beta)\) is a pair of constant scalar parameters. We also define \(\lambda^{\sharp}=(\beta,\alpha)\), obtained by interchanging the two parameters. To study the second-order bilinear equations, we introduce the following bilinear operator:
\begin{equation}
\mathcal{B}=\sum_{z=x,y}\bigl((z^{2}-\zeta^{2})D_{z}^{2}+2z\partial_{z}\bigr),
\label{bil:operator_B}
\end{equation}
which at \(\zeta=1\) reduces to \(\mathcal{L}_{n}+2n^{2}\) in \eqref{intro:operator_Ln}. Introducing also the Euler operator \(\mathcal{E}_{xy}=x\partial_{x}+y\partial_{y}\) and the ordinary differential operator:
\begin{equation}
L_{z}=(z^{2}-\zeta^{2})\partial_{z}^{2}+z\partial_{z},\qquad z=x,y,
\label{bil:operator_Lz}
\end{equation}
we can write:
\begin{equation}
(\mathcal{B}-\mathcal{E}_{xy})(f\cdot g)=\sum_{z=x,y}\bigl((L_{z}f)g+f(L_{z}g)-2(z^{2}-\zeta^{2})(\partial_{z}f)(\partial_{z}g)\bigr).
\label{bil:B_minus_E}
\end{equation}

Before stating the theorem, we note the following property: under the simultaneous rescaling \((x,y,\zeta)\mapsto(tx,ty,t\zeta)\), the \(j\)-th component of \(U(z)\) acquires a factor \(t^{2j-1}\). Consequently, the matrix elements of \(H\) transform as follows:
\begin{equation}
H_{ij}(tx,ty;t\zeta)=t^{(2i-1)+(2j-1)}H_{ij}(x,y;\zeta).
\end{equation}
The components of the border vectors \(r,w,I\) transform in the same way as those of \(U(z)\). Thus, using the Pfaffian identity (given later in \eqref{gen:pfaffian_congruence}), we obtain:
\begin{equation}
A(tx,ty;t\zeta)=t^{\Tr E}A(x,y;\zeta),\qquad B(tx,ty;t\zeta)=t^{\Tr E}B(x,y;\zeta),
\end{equation}
where:
\begin{equation}
\Tr E=\sum_{j=1}^{n}(2j-1)=n^{2}.
\end{equation}
This shows that \(A\) and \(B\), and therefore the generating functions \(\mathcal{F}(\lambda)\) and \(\mathcal{C}(\lambda)\) defined in \eqref{bil:generating_functions}, are homogeneous polynomials of degree \(n^{2}\) in \(x,y,\zeta\). By Euler's theorem, any homogeneous polynomial \(G(x,y,\zeta)\) of degree \(2n^{2}\) satisfies:
\begin{equation}
(\mathcal{E}_{xy}+\zeta\partial_{\zeta})G=2n^{2}G.
\label{diff:euler_homogeneity}
\end{equation}
Note that this identity applies to the products of any two of the Pfaffians \(A,B,\overline{A},\overline{B}\).

We can now formulate the main result of this paper.

\begin{theorem}
\label{thm:main}
For any positive integer \(n\), real \(x,y,\zeta,p,q\) with \(p^{2}+q^{2}=1\), and arbitrary constant scalar pairs \(\lambda=(\alpha,\beta)\) and \(\mu=(a,b)\), the functions \(\mathcal{F}\) and \(\mathcal{C}\) satisfy:
\begin{align}
 & D_{z}\big(\mathcal{F}(\lambda)\cdot\mathcal{F}(\mu)-\varepsilon_{z}\mathcal{C}(\lambda)\cdot\mathcal{C}(\mu)\big) = 0,\qquad z=x,y,\label{bil:master_first_order}\\
 & \mathcal{B}(\mathcal{F}(\lambda)\cdot\mathcal{C}(\mu)) = 2n^{2}\mathcal{F}(\lambda)\mathcal{C}(\mu)+(\alpha a-\beta b)K_{n},\label{bil:master_second_order}
\end{align}
where \(\varepsilon_{x}=1\), \(\varepsilon_{y}=-1\), and:
\begin{equation}
K_{n}=\zeta\partial_{\zeta}(A\overline{A}-B\overline{B})=(2n^{2}-x\partial_{x}-y\partial_{y})(A\overline{A}-B\overline{B}).
\label{gen:K_explicit}
\end{equation}
\end{theorem}
\begin{remark}
From the definitions \eqref{bil:generating_functions}, we have:
\begin{equation}
\mathcal{C}(\lambda^{\sharp})\mathcal{F}(\mu^{\sharp})-\mathcal{F}(\lambda)\mathcal{C}(\mu)=(\alpha a-\beta b)(A\overline{A}-B\overline{B}).
\label{bil:parameter_identity}
\end{equation}
Using \eqref{diff:euler_homogeneity} and the definition of \(K_{n}\) in \eqref{gen:K_explicit}, we can therefore write \eqref{bil:master_second_order} equivalently as:
\begin{equation}
(\mathcal{B}-\mathcal{E}_{xy})(\mathcal{F}(\lambda)\cdot\mathcal{C}(\mu))=\zeta\partial_{\zeta}\bigl(\mathcal{C}(\lambda^{\sharp})\mathcal{F}(\mu^{\sharp})\bigr).
\label{bil:second_order_equivalent}
\end{equation}
\end{remark}
\noindent An immediate consequence of the above Theorem is:
\begin{corollary}
At \(\zeta=1\), the Pfaffians \(A\) and \(B\) satisfy the four bilinear Ernst equations \eqref{intro:bilinear_1}-\eqref{intro:bilinear_4}.
\end{corollary}
\begin{proof}
Setting \(\zeta=1\) in Theorem~\ref{thm:main}, we have \(\mathcal{B}-2n^{2}=\mathcal{L}_{n}\). Equations \eqref{intro:bilinear_1} and \eqref{intro:bilinear_2} follow from \eqref{bil:master_first_order} by setting \(\lambda=(0,1)\) and \(\mu=(1,0)\). Equation \eqref{intro:bilinear_3} follows from \eqref{bil:master_second_order} with \(\lambda=(1,0)\) and \(\mu=(0,1)\). Finally, adding \eqref{bil:master_second_order} evaluated at \(\lambda=\mu=(1,0)\) and at \(\lambda=\mu=(0,1)\), we obtain \eqref{intro:bilinear_4}.
\end{proof}

\noindent In the terminology of Theorem~\ref{bil:theorem_local_lift}, the corollary identifies an explicit bilinear lift of the Yamazaki-Hori family, with $g=(-1)^{n-1}\overline A$ and $f=B$ on patches where $B\ne0$. The constant sign does not affect the four equations. The remaining sections prove Theorem~\ref{thm:main} directly from the Pfaffian representation.

\section{Grassmann representation}
\label{sec:grass}

The first step in the proof of the main theorem is to express the Pfaffians \(A\) and \(B\) in \eqref{bil:AB} and their complex conjugates as Grassmann integrals. This allows us to treat even and odd \(n\) simultaneously and to calculate the Hirota derivatives through deformations of the Gaussian action and the corresponding Grassmann insertions.

Let \(M\) be an antisymmetric matrix of order \(d\), and let \(\Theta=(\theta_{1},\ldots,\theta_{d})^{T}\) be a vector of Grassmann variables satisfying \(\theta_{i}\theta_{j}=-\theta_{j}\theta_{i}\). For a column vector \(u=(u_{1},\ldots,u_{d})^{T}\) and a polynomial \(P(\Theta)\) in the Grassmann variables, we define:
\begin{equation}
S_{M}=\frac{1}{2}\Theta^{T}M\Theta,\qquad \ell_{u}=\Theta^{T}u,\qquad \langle P\rangle_{M}=\int d\Theta\,P(\Theta)e^{S_{M}}.
\label{grass:grassmann_moment}
\end{equation}
The integration over the Grassmann variables extracts the coefficient of \(\theta_{1}\cdots\theta_{d}\), with the normalization \(\int d\Theta\,\theta_{1}\cdots\theta_{d}=1\). Since the action \(S_{M}\) is even, only the terms in \(P(\Theta)\) of parity \(d\bmod 2\) contribute to \(\langle P\rangle_{M}\). We use left Grassmann derivatives, defined by \(\partial_{\theta_{i}}\theta_{j}=\delta_{ij}\) and the graded product rule:
\begin{equation}
\partial_{\theta_{i}}(FG)=(\partial_{\theta_{i}}F)G+(-1)^{|F|}F\partial_{\theta_{i}}G,
\label{gen:graded_product_rule}
\end{equation}
where \(F\) is a homogeneous Grassmann polynomial of parity \(|F|\in\{0,1\}\).

We will use the following elementary identities.
\begin{lemma}\label{gen:lemma_elementary_pfaffians}
For column vectors \(u,v\) of length \(d\) and a commuting scalar \(t\), the following identities hold:
\begin{enumerate}
\renewcommand{\labelenumi}{(\roman{enumi})}
\item For even \(d\),
\begin{align}
\pf M & =\langle 1\rangle_{M},\label{gen:pfaffian_gaussian}\\
\pf\begin{pmatrix} M & u & v\\ -u^{T} & 0 & 0\\ -v^{T} & 0 & 0 \end{pmatrix} & =-\langle\ell_{u}\ell_{v}\rangle_{M}.
\label{gen:grassmann_two_borders}
\end{align}
For odd \(d\),
\begin{equation}
\pf\begin{pmatrix} M & u\\ -u^{T} & 0 \end{pmatrix}=\langle\ell_{u}\rangle_{M}.
\label{gen:grassmann_one_border}
\end{equation}

\item For arbitrary \(d\),
\begin{equation}
\frac{1}{2}\Theta^{T}(u\wedge v)\Theta=\ell_{u}\ell_{v},\qquad e^{S_{M+tu\wedge v}}=(1+t\ell_{u}\ell_{v})e^{S_{M}}.
\label{gen:grassmann_rank_two}
\end{equation}

\item For even \(d\) and any \(d\times d\) matrix \(T\) with commuting scalar entries,
\begin{equation}
\pf(TMT^{T})=(\det T)\pf M.
\label{gen:pfaffian_congruence}
\end{equation}

\item For odd \(d\),
\begin{equation}
\pf\begin{pmatrix} M+tu\wedge v & v\\ -v^{T} & 0 \end{pmatrix}=\pf\begin{pmatrix} M & v\\ -v^{T} & 0 \end{pmatrix}.
\label{gen:pfaffian_border_invariance}
\end{equation}

\item For even \(d\geq 2\),
\begin{equation}
\pf M=\sum_{j=1}^{d-1}(-1)^{j+1}M_{j,d}\pf M_{\widehat{j},\widehat{d}},
\label{gen:pfaffian_last_column}
\end{equation}
where \(M_{\widehat{j},\widehat{d}}\) is the principal submatrix obtained by deleting rows and columns \(j,d\), retaining the original order of the remaining indices.
\end{enumerate}
\end{lemma}
\begin{proof}
The identity \eqref{gen:pfaffian_gaussian} in part (i) and the identities in parts (iii), (iv) and (v) were proved in \cite{Melikyan2026pf} (see Appendix A and Eqs.~(94) and (53) therein).

To prove the bordered Pfaffian identities in part (i), we extend the Grassmann vector \(\Theta\) to \((\Theta^{T},\eta)^{T}\) and \((\Theta^{T},\eta,\eta')^{T}\) for matrices with one and two additional rows and columns, respectively. The corresponding actions are \(S_{M}+\ell_{u}\eta\) and \(S_{M}+\ell_{u}\eta+\ell_{v}\eta'\). Since
\begin{align}
e^{\ell_{u}\eta} & =1+\ell_{u}\eta,\\
e^{\ell_{u}\eta+\ell_{v}\eta'} & =1+\ell_{u}\eta+\ell_{v}\eta'-\ell_{u}\ell_{v}\eta\eta',
\end{align}
extracting the coefficients of the ordered top monomials \(\theta_{1}\cdots\theta_{d}\eta\) and \(\theta_{1}\cdots\theta_{d}\eta\eta'\) gives \eqref{gen:grassmann_one_border} and \eqref{gen:grassmann_two_borders}, respectively. Finally, since \(\ell_{u}\ell_{v}=-\ell_{v}\ell_{u}\) and \((\ell_{u}\ell_{v})^{2}=0\), we have
\begin{equation}
S_{M+tu\wedge v}=S_{M}+t\ell_{u}\ell_{v},\qquad
e^{S_{M+tu\wedge v}}=(1+t\ell_{u}\ell_{v})e^{S_{M}},
\end{equation}
which establishes \eqref{gen:grassmann_rank_two} independently of the parity of \(d\).
\end{proof}

We now take \(d=n\). It follows from \eqref{bil:pairing_H} and \eqref{bil:vectors_r_w_I} that:
\begin{equation}
H_{,z}=w_{,z}\wedge r,\qquad w_{,z}=\varepsilon_{z}r_{,z},\qquad \overline{H}=H+r\wedge w,\qquad z=x,y, \label{gen:rank_two_flow}
\end{equation}
where \(H_{,z}=\partial_z H\), \(w_{,z}=\partial_z w\), and \(r_{,z}=\partial_z r\). Using part (ii) of Lemma~\ref{gen:lemma_elementary_pfaffians}, we obtain:
\begin{align}
e^{S_{\overline{H}}} & = (1+\ell_{r}\ell_{w})e^{S_{H}},\label{gen:grassmann_conjugation}\\
\partial_{z}S_{H} & = \ell_{w_{,z}}\ell_{r}.
\label{gen:grassmann_action_flows}
\end{align}
The first identity in \eqref{gen:grassmann_conjugation} allows us to express the conjugate Pfaffians using the same action \(S_{H}\) as for \(A\) and \(B\). By part (i) of Lemma~\ref{gen:lemma_elementary_pfaffians}, the Grassmann representations of \(A\) for even and odd \(n\) involve the integrands \(e^{S_{H}}\) and \(\ell_{r}e^{S_{H}}\), respectively. The corresponding integrands for \(\overline{A}\) are \(e^{S_{\overline{H}}}\) and \(\ell_{w}e^{S_{\overline{H}}}\). Using \eqref{gen:grassmann_conjugation} and \(\ell_{w}^{2}=0\), we obtain:
\begin{equation}
\begin{alignedat}{2}
e^{S_{H}} & =\mathscr{U}_{0}e^{S_{H}}, &\qquad \ell_{r}e^{S_{H}} & =\mathscr{U}_{1}e^{S_{H}},\\
e^{S_{\overline{H}}} & =\mathscr{V}_{0}e^{S_{H}}, &\qquad \ell_{w}e^{S_{\overline{H}}} & =\mathscr{V}_{1}e^{S_{H}},
\end{alignedat}
\end{equation}
where:
\begin{equation}
\begin{alignedat}{2}
\mathscr{U}_{0} & =1, &\qquad \mathscr{U}_{1} & =\ell_{r},\\
\mathscr{V}_{0} & =1+\ell_{r}\ell_{w}, &\qquad \mathscr{V}_{1} & =\ell_{w}.
\end{alignedat}
\label{gen:elementary_integrands}
\end{equation}
The subscripts \(0\) and \(1\) denote even and odd Grassmann parity of these polynomials.

To represent the Pfaffian borders involving the vector \(I=U(\zeta)\) defined in \eqref{bil:vectors_r_w_I}, we introduce the linear form:
\begin{equation}
\chi=\ell_{I}=\Theta^{T}U(\zeta).
\label{gen:chi}
\end{equation}
\begin{proposition}\label{gen:prop_universal_AB}
Denote the parity of \(n\) by \(\nu\), so that \(\nu=0\) for even \(n\) and \(\nu=1\) for odd \(n\). The Pfaffians \(A,B\) defined in \eqref{bil:AB} and their complex conjugates can be written in the form:
\begin{align}
A & =\langle\mathscr{U}_{\nu}\rangle_{H}, &\qquad B & =\langle\chi\mathscr{U}_{1-\nu}\rangle_{H}, \label{gen:universal_AB_1}\\
\overline{A} & =\langle\mathscr{V}_{\nu}\rangle_{H}, &\qquad \overline{B} & =\langle\chi\mathscr{V}_{1-\nu}\rangle_{H}. \label{gen:universal_AB_2}
\end{align}

\end{proposition}
\begin{proof}
Using part (i) of Lemma~\ref{gen:lemma_elementary_pfaffians}, for odd \(n\) we have \(A=\langle\ell_{r}\rangle_{H}\) and \(B=\langle\chi\rangle_{H}\). Similarly, for even \(n\) we have \(A=\langle 1\rangle_{H}\) and \(B=-\langle\ell_{r}\chi\rangle_{H}=\langle\chi\ell_{r}\rangle_{H}\). Hence, both cases are described by \eqref{gen:universal_AB_1}.

Using \eqref{gen:grassmann_conjugation} and \(w=\overline{r}\), we find
\begin{align}
\overline{\mathscr{U}_{0}e^{S_{H}}} & =e^{S_{\overline{H}}}=(1+\ell_{r}\ell_{w})e^{S_{H}}=\mathscr{V}_{0}e^{S_{H}},\\
\overline{\mathscr{U}_{1}e^{S_{H}}} & =\ell_{w}e^{S_{\overline{H}}}=\ell_{w}e^{S_{H}}=\mathscr{V}_{1}e^{S_{H}}.
\end{align}
Thus, complex conjugation interchanges the integrands \(\mathscr{U}_{j}e^{S_{H}}\) and \(\mathscr{V}_{j}e^{S_{H}}\), leaving \(\chi=\ell_{I}\) unchanged since \(I\) is real. This gives the representations of \(\overline{A}\) and \(\overline{B}\) in  \eqref{gen:universal_AB_2}.
\end{proof}

\noindent Substituting \eqref{gen:universal_AB_1} and \eqref{gen:universal_AB_2} into \eqref{bil:generating_functions}, we obtain:
\begin{equation}
\mathcal{F}(\lambda)=\langle P_{\lambda}\rangle_{H},\qquad \mathcal{C}(\lambda)=\langle Q_{\lambda}\rangle_{H},
\label{gen:homogeneous_realization}
\end{equation}
where we have introduced the Grassmann polynomials
\begin{equation}
\begin{aligned}
P_{\lambda} & =\alpha\chi\mathscr{U}_{1-\nu}+\beta\mathscr{V}_{\nu},\\
Q_{\lambda} & =\alpha\chi\mathscr{V}_{1-\nu}+\beta\mathscr{U}_{\nu}.
\end{aligned}
\label{gen:homogeneous_integrands}
\end{equation}
Note that both polynomials have Grassmann parity \(\nu\), and that one is obtained from the other by interchanging \(\mathscr{U}_{j}\) and \(\mathscr{V}_{j}\). We have now expressed both \(\mathcal{F}(\lambda)\) and \(\mathcal{C}(\lambda)\) as Grassmann integrals with the same Gaussian action \(S_{H}\) but different polynomial factors.

\begin{remark}
The four elementary Grassmann polynomials in \eqref{gen:elementary_integrands} can be arranged into the supermatrix:
\begin{equation}
\mathscr{M}=
\begin{pmatrix}
\mathscr{U}_{0} & \mathscr{V}_{1}\\
\mathscr{U}_{1} & \mathscr{V}_{0}
\end{pmatrix}
=
\begin{pmatrix}
1 & 0\\
\ell_{r} & 1
\end{pmatrix}
\begin{pmatrix}
1 & \ell_{w}\\
0 & 1
\end{pmatrix}.
\label{gen:elementary_matrix}
\end{equation}
Both triangular factors have unit Berezinian, and hence \(\mathscr{M}\in SL(1|1;\Lambda_{n})\), where \(\Lambda_{n}\) denotes the Grassmann algebra generated by the components of \(\Theta\).
\end{remark}

\section{Generating identities}
\label{sec:gen}

To prove the bilinear equations, we need to calculate the Hirota derivatives of the generating functions. Instead of calculating these derivatives directly from their definition, we consider the product \(f(z+h)g(z-h)\), where \(z=x,y,\zeta\), with the other two variables held fixed. Expanding both functions in powers of \(h\) and collecting terms of the same order, we obtain the generating series for the Hirota derivatives (see \cite[Sec.~1.6]{Hirota:2009fa}):
\begin{equation}
e^{hD_{z}}(f\cdot g)=f(z+h)g(z-h)=\sum_{k=0}^{\infty}\frac{h^{k}}{k!}D_{z}^{k}(f\cdot g).
\label{gen:hirota_shift_series}
\end{equation}
Although for the bilinear Ernst equations we only need the terms up to order \(h^{2}\), it is interesting to study the entire series. As we will see, the Grassmann representation obtained in the previous section allows us to calculate the finite displacements exactly, without expanding in powers of \(h\). Apart from simplifying the derivation of the bilinear Ernst equations, this approach gives us access to Hirota derivatives of arbitrary order, which may be useful in establishing further bilinear relations.

\subsection{Finite deformations}
\label{sec:def}

To calculate the Hirota derivatives of the functions \(\mathcal{F}(\lambda)\) and \(\mathcal{C}(\lambda)\) defined in \eqref{bil:generating_functions}, we first determine the variation of the Grassmann action \(S_{H}\) under finite displacements in \(x,y,\zeta\). Consider first a shift \(z\to z+h\), where \(z=x,y\). In what follows, the dependence on the other variables is suppressed, and we use the notation:
\begin{equation}
\Delta_{h}r=r(z+h)-r(z),\qquad \Delta_{h}w=w(z+h)-w(z).
\end{equation}
Integrating \eqref{gen:rank_two_flow}, we obtain:
\begin{align}
H(z+h)-H(z) & =\int_{0}^{h}w_{,z}(z+t)\wedge r(z+t)\,dt\notag\\
& =\Delta_{h}w\wedge r(z)+\omega_{z}(h),
\label{gen:finite_shift_H}
\end{align}
where:
\begin{equation}
\omega_{z}(h)=\int_{0}^{h}w_{,z}(z+t)\wedge\bigl(r(z+t)-r(z)\bigr)\,dt.\label{gen:area_matrix}
\end{equation}
Using the definitions of \(r\) and \(w\) in \eqref{bil:vectors_r_w_I}, we find:
\begin{equation}
\omega_{z}(h)=c_{z}\Omega(z,h),\qquad c_{x}=p^{2},\quad c_{y}=q^{2},
\label{gen:area_factorization}
\end{equation}
where we have introduced the antisymmetric matrix
\begin{equation}
\Omega(z,h)=\int_{0}^{h}U'(z+t)\wedge\bigl(U(z+t)-U(z)\bigr)\,dt.
\label{gen:universal_area}
\end{equation}
Note that \(\Omega(z,h)\) is real and depends only on \(z\) and \(h\). The matrices \(\omega_{x}(h)\) and \(\omega_{y}(h)\) are therefore independent of the lower integration limit \(\zeta\).\footnote{Setting \(b(t)=U(z+t)-U(z)\) and \(db=U'(z+t)\,dt\), we have \(\Omega(z,h)=-\int_{0}^{h}b\wedge db\). Each component of \(-\Omega(z,h)/2\) is thus the signed area enclosed by the projection of the curve \(b(t)\) onto the corresponding coordinate plane and the line segment joining its endpoints.} The expansion of \(\Omega(z,h)\) in powers of \(h\) is derived in \ref{app:area_expansion} and starts at order \(h^{3}\).

Using part (ii) of Lemma~\ref{gen:lemma_elementary_pfaffians}, we obtain the exact identity:
\begin{equation}
e^{S_{H(z+h)}}=e^{S_{\omega_{z}(h)}}(1+\ell_{\Delta_{h}w}\ell_{r})e^{S_{H}}.
\label{gen:finite_shift_action}
\end{equation}
This identity allows us to calculate \(\mathcal{F}(\lambda;z+h)\) and \(\mathcal{C}(\lambda;z+h)\). We first determine how the integrands \(\mathscr{U}_{j}e^{S_{H}}\) and \(\mathscr{V}_{j}e^{S_{H}}\) change under the shift \(z\to z+h\). Since \(\mathscr{U}_{0}=1\) and \(\mathscr{U}_{1}=\ell_{r}\), it follows  from \eqref{gen:finite_shift_action} that:
\begin{equation}
\mathscr{U}_{0}(z+h)e^{S_{H(z+h)}}=\bigl(\mathscr{U}_{0}+\ell_{\Delta_{h}w}\mathscr{U}_{1}\bigr)e^{S_{H+\omega_{z}(h)}}.
\end{equation}
Similarly, multiplying \eqref{gen:finite_shift_action} by \(\ell_{r(z+h)}=\ell_{r}+\ell_{\Delta_{h}r}\) from the left, we obtain:
\begin{align}
\mathscr{U}_{1}(z+h)e^{S_{H(z+h)}} & =(\ell_{r}+\ell_{\Delta_{h}r})(1+\ell_{\Delta_{h}w}\ell_{r})e^{S_{H+\omega_{z}(h)}}\notag\\
 & =\bigl(\mathscr{U}_{1}+\ell_{\Delta_{h}r}\mathscr{U}_{0}\bigr)e^{S_{H+\omega_{z}(h)}},
\end{align}
where we have used \(\ell_{r}^{2}=0\) and \(\Delta_{h}w=\varepsilon_{z}\Delta_{h}r\).

The corresponding expressions for \(\mathscr{V}_{0}\) and \(\mathscr{V}_{1}\) follow by complex conjugation. Indeed, since \(\omega_{z}(h)\) is real for real \(h\), we have:
\begin{equation}
\overline{\mathscr{U}_{j}e^{S_{H+\omega_{z}(h)}}}=\mathscr{V}_{j}e^{S_{H+\omega_{z}(h)}},\qquad j=0,1.
\end{equation}
Collecting these results, we obtain:\footnote{The four identities in \eqref{gen:elementary_shifts} can be combined into a single matrix equation using the supermatrix \(\mathscr{M}\) introduced in \eqref{gen:elementary_matrix}:
\begin{equation}
\mathscr{M}(z+h)e^{S_{H(z+h)}}=e^{\mathscr{N}_{z}(h)}\mathscr{M}(z)e^{S_{H+\omega_{z}(h)}},
\label{gen:supermatrix_displacement}
\end{equation}
where:
\begin{equation}
\mathscr{N}_{z}(h)=
\begin{pmatrix}
0 & \ell_{\Delta_{h}w}\\
\ell_{\Delta_{h}r} & 0
\end{pmatrix}.
\end{equation}
Since \(\Delta_{h}w=\varepsilon_{z}\Delta_{h}r\), we have \(\mathscr{N}_{z}(h)^{2}=0\), and hence \(e^{\mathscr{N}_{z}(h)}=1+\mathscr{N}_{z}(h)\).}
\begin{equation}
\begin{aligned}
\mathscr{U}_{0}(z+h)e^{S_{H(z+h)}} & =\bigl(\mathscr{U}_{0}+\ell_{\Delta_{h}w}\mathscr{U}_{1}\bigr)e^{S_{H+\omega_{z}(h)}},\\
\mathscr{U}_{1}(z+h)e^{S_{H(z+h)}} & =\bigl(\mathscr{U}_{1}+\ell_{\Delta_{h}r}\mathscr{U}_{0}\bigr)e^{S_{H+\omega_{z}(h)}},\\
\mathscr{V}_{0}(z+h)e^{S_{H(z+h)}} & =\bigl(\mathscr{V}_{0}+\ell_{\Delta_{h}r}\mathscr{V}_{1}\bigr)e^{S_{H+\omega_{z}(h)}},\\
\mathscr{V}_{1}(z+h)e^{S_{H(z+h)}} & =\bigl(\mathscr{V}_{1}+\ell_{\Delta_{h}w}\mathscr{V}_{0}\bigr)e^{S_{H+\omega_{z}(h)}}.
\end{aligned}
\label{gen:elementary_shifts}
\end{equation}
All quantities on the right-hand sides, apart from the explicit displacements, are evaluated at \(z\). Note that \eqref{gen:elementary_shifts} are exact identities for arbitrary real \(h\), obtained without expanding in powers of \(h\).

The next step is to calculate the finite shifts of the integrands \(P_{\lambda}e^{S_{H}}\) and \(Q_{\lambda}e^{S_{H}}\) appearing in \eqref{gen:homogeneous_realization}. To combine the identities in \eqref{gen:elementary_shifts} for even and odd \(n\), we introduce the vectors:
\begin{equation}
u_{1}=(1-\nu)r+\nu w,\qquad u_{2}=(1-\nu)w+\nu r.
\label{gen:parity_vectors}
\end{equation}
It follows from \eqref{gen:rank_two_flow} that \(u_{1,z}=\varepsilon_{z}u_{2,z}\), where \(u_{j,z}=\partial_z u_j\).

Consider first the Grassmann representation of \(\mathcal{F}(\lambda)\) in \eqref{gen:homogeneous_realization}. Substituting \eqref{gen:elementary_shifts} into the definition of \(P_{\lambda}\) in \eqref{gen:homogeneous_integrands} and using \eqref{gen:parity_vectors}, we obtain:
\begin{align}
P_{\lambda}(z+h)e^{S_{H(z+h)}} =\bigl[P_{\lambda}+\ell_{\Delta_{h}u_{1}}(-\alpha\chi\mathscr{U}_{\nu}+\beta\mathscr{V}_{1-\nu})\bigr]e^{S_{H+\omega_{z}(h)}},
\end{align}
The corresponding expression for \(Q_{\lambda}\) is obtained by interchanging \(\mathscr{U}_{j}\) and \(\mathscr{V}_{j}\), as well as \(u_{1}\) and \(u_{2}\). Defining:
\begin{equation}
\begin{aligned}
R_{\lambda} & =-\alpha\chi\mathscr{U}_{\nu}+\beta\mathscr{V}_{1-\nu},\\
T_{\lambda} & =-\alpha\chi\mathscr{V}_{\nu}+\beta\mathscr{U}_{1-\nu},
\end{aligned}
\label{gen:complementary_integrands}
\end{equation}
we obtain:
\begin{equation}
\begin{aligned}
P_{\lambda}(z+h)e^{S_{H(z+h)}} & =\bigl(P_{\lambda}+\ell_{\Delta_{h}u_{1}}R_{\lambda}\bigr)e^{S_{H+\omega_{z}(h)}},\\
Q_{\lambda}(z+h)e^{S_{H(z+h)}} & =\bigl(Q_{\lambda}+\ell_{\Delta_{h}u_{2}}T_{\lambda}\bigr)e^{S_{H+\omega_{z}(h)}}.
\end{aligned}
\label{gen:homogeneous_shift}
\end{equation}
Finally, using \eqref{gen:homogeneous_realization}, we find:
\begin{equation}
\begin{aligned}
\mathcal{F}(\lambda;z+h) & =\left\langle P_{\lambda}+\ell_{\Delta_{h}u_{1}}R_{\lambda}\right\rangle_{H+\omega_{z}(h)},\\
\mathcal{C}(\lambda;z+h) & =\left\langle Q_{\lambda}+\ell_{\Delta_{h}u_{2}}T_{\lambda}\right\rangle_{H+\omega_{z}(h)}.
\end{aligned}
\label{gen:finite_displacement_FC}
\end{equation}

It remains to calculate the finite shifts of \(\mathcal{F}(\lambda)\) and \(\mathcal{C}(\lambda)\) with respect to \(\zeta\). Unlike the shifts in \(x,y\), a shift in \(\zeta\) changes both the action \(S_{H}\) and the linear form \(\chi\), while leaving \(r,w\) unchanged. From \eqref{bil:pairing_H} and \(p^{2}+q^{2}=1\), we have:
\begin{equation}
H(\zeta+h)-H(\zeta)=-\int_{0}^{h}U'(\zeta+t)\wedge U(\zeta+t)\,dt.
\end{equation}
Similarly to \eqref{gen:finite_shift_H}, we write:
\begin{equation}
H(\zeta+h)-H(\zeta)=-\Delta_{h}I\wedge I+\omega_{\zeta}(h),
\label{gen:finite_shift_H_zeta}
\end{equation}
where:
\begin{equation}
\Delta_{h}I=U(\zeta+h)-U(\zeta),\qquad \omega_{\zeta}(h)=-\Omega(\zeta,h).
\label{gen:zeta_displacement}
\end{equation}
Introducing \(c_{\zeta}=-1\), we can write the deformation matrices for all three variables as
\begin{equation}
\omega_{z}(h)=c_{z}\Omega(z,h),\qquad z=x,y,\zeta,
\end{equation}
where \(\Omega(z,h)\) is defined in \eqref{gen:universal_area}. We therefore have \(\omega_{z}(h)=\bigO(h^{3})\) for all three variables.

Using \eqref{gen:grassmann_rank_two} in \eqref{gen:finite_shift_H_zeta}, together with the definition of \(\chi\) in \eqref{gen:chi}, we obtain:
\begin{equation}
e^{S_{H(\zeta+h)}}=(1-\ell_{\Delta_{h}I}\chi)e^{S_{H+\omega_{\zeta}(h)}},\qquad \chi(\zeta+h)=\chi+\ell_{\Delta_{h}I}.
\label{gen:finite_shift_action_zeta}
\end{equation}
Since the elementary polynomials \(\mathscr{U}_{j},\mathscr{V}_{j}\) in \eqref{gen:elementary_integrands} are independent of \(\zeta\), it follows from \eqref{gen:homogeneous_integrands} that:
\begin{align}
P_{\lambda}(\zeta+h)e^{S_{H(\zeta+h)}}
 & =\bigl(P_{\lambda}+\alpha\ell_{\Delta_{h}I}\mathscr{U}_{1-\nu}\bigr)(1-\ell_{\Delta_{h}I}\chi)e^{S_{H+\omega_{\zeta}(h)}}\notag\\
 & =\bigl[P_{\lambda}+\ell_{\Delta_{h}I}(\alpha\mathscr{U}_{1-\nu}-\chi P_{\lambda})\bigr]e^{S_{H+\omega_{\zeta}(h)}}\notag\\
 & =\bigl(P_{\lambda}+\ell_{\Delta_{h}I}T_{\lambda^{\sharp}}\bigr)e^{S_{H+\omega_{\zeta}(h)}},
\end{align}
where we have used \(\ell_{\Delta_{h}I}^{2}=\chi^{2}=0\) and the definition of \(T_{\lambda}\) in \eqref{gen:complementary_integrands}. Interchanging \(\mathscr{U}_{j}\) and \(\mathscr{V}_{j}\), we obtain the corresponding expression for \(Q_{\lambda}\). Hence,
\begin{equation}
\begin{aligned}
\mathcal{F}(\lambda;\zeta+h) & =\left\langle P_{\lambda}+\ell_{\Delta_{h}I}T_{\lambda^{\sharp}}\right\rangle_{H+\omega_{\zeta}(h)},\\
\mathcal{C}(\lambda;\zeta+h) & =\left\langle Q_{\lambda}+\ell_{\Delta_{h}I}R_{\lambda^{\sharp}}\right\rangle_{H+\omega_{\zeta}(h)}.
\end{aligned}
\label{gen:finite_displacement_FC_zeta}
\end{equation}
Comparing \eqref{gen:finite_displacement_FC} and \eqref{gen:finite_displacement_FC_zeta}, we see that the finite displacements in \(x,y,\zeta\) have the same structure. In each case, the change in the Grassmann polynomial is linear in the displacement vector, while the remaining change in the action is described by the matrix \(\omega_{z}(h)\).

Combining these finite displacement identities with \eqref{gen:hirota_shift_series}, we arrive at the exact generating identities for the Hirota derivatives. For \(z=x,y\), we have:
\begin{align}
e^{hD_{z}}\bigl(\mathcal{F}(\lambda)\cdot\mathcal{C}(\mu)\bigr)
 & =\left\langle P_{\lambda}+\ell_{\Delta_{h}u_{1}}R_{\lambda}\right\rangle_{H+\omega_{z}(h)}\notag\\
 & \qquad\times\left\langle Q_{\mu}+\ell_{\Delta_{-h}u_{2}}T_{\mu}\right\rangle_{H+\omega_{z}(-h)},
\label{gen:exact_generating_identity}
\end{align}
while for the lower limit variable \(\zeta\), we obtain:
\begin{align}
e^{hD_{\zeta}}\bigl(\mathcal{F}(\lambda)\cdot\mathcal{C}(\mu)\bigr)
 & =\left\langle P_{\lambda}+\ell_{\Delta_{h}I}T_{\lambda^{\sharp}}\right\rangle_{H+\omega_{\zeta}(h)}\notag\\
 & \qquad\times\left\langle Q_{\mu}+\ell_{\Delta_{-h}I}R_{\mu^{\sharp}}\right\rangle_{H+\omega_{\zeta}(-h)}.
\label{gen:exact_generating_identity_zeta}
\end{align}
The corresponding identities for the products \(\mathcal{F}(\lambda)\cdot\mathcal{F}(\mu)\) and \(\mathcal{C}(\lambda)\cdot\mathcal{C}(\mu)\) follow in the same way.

The importance of \eqref{gen:exact_generating_identity} and \eqref{gen:exact_generating_identity_zeta} is that the entire dependence on the displacement parameter \(h\) is contained in the displacement vectors and the antisymmetric matrices \(\omega_{z}(\pm h)\), whose exact expansion is given by \eqref{gen:area_series}. Using \(\langle Pe^{S_{\omega}}\rangle_{H}=\langle P\rangle_{H+\omega}\), the Hirota derivatives of arbitrary order with respect to any of the three variables \(x,y,\zeta\) can therefore be calculated by extracting the coefficients of powers of \(h\) from the Grassmann polynomials, while keeping the original action \(S_{H}\) unchanged.

\subsection{Polynomial expansion}
\label{gen:expansion}

To calculate the first- and second-order Hirota derivatives, it is sufficient to keep the terms up to the second order in \(h\) in the finite shift identities. Since \(\omega_{x}(h),\omega_{y}(h)=\bigO(h^{3})\), it follows from \eqref{gen:finite_displacement_FC} that:
\begin{align}
\mathcal{F}(\lambda;x+h,y;\zeta) & =\mathcal{F}(\lambda;x,y;\zeta)+\left\langle\ell_{\Delta_{h}u_{1}}R_{\lambda}\right\rangle_{H}+\bigO(h^{3}),\\
\mathcal{F}(\lambda;x,y+h;\zeta) & =\mathcal{F}(\lambda;x,y;\zeta)+\left\langle\ell_{\Delta_{h}u_{1}}R_{\lambda}\right\rangle_{H}+\bigO(h^{3}),
\end{align}
where in the first equation \(\Delta_{h}u_{1}\) denotes the displacement in \(x\) with \(y,\zeta\) fixed, and in the second equation the displacement in \(y\) with \(x,\zeta\) fixed. Analogous expressions hold for \(\mathcal{C}(\lambda)\), with \(u_{1},R_{\lambda}\) replaced by \(u_{2},T_{\lambda}\), respectively.

Since both displacements have the same structure, in what follows we denote the displaced variable by \(z\), with \(z\in\{x,y\}\), and suppress the dependence on the variables held fixed. Thus, up to the second order in \(h\), the variation of the generating functions is determined entirely by the displacement vectors \(\Delta_{h}u_{1}\) and \(\Delta_{h}u_{2}\). To calculate these vectors, we introduce the coefficients:
\begin{equation}
\kappa_{x}=p,\qquad \kappa_{y}=(-1)^{\nu}iq,
\label{diff:kappa_coefficients}
\end{equation}
which satisfy: \(\kappa_{z}\overline{\kappa_{z}}=c_{z}\) and \(\overline{\kappa_{z}}=\varepsilon_{z}\kappa_{z}\). Using \(U(z)=zV(z^{2})\), with \(U(z)\) and \(V(s)\) defined in \eqref{bil:polynomial_basis} and \eqref{diff:matrix_E}, respectively, we can write the vectors \(u_{1},u_{2}\) defined in \eqref{gen:parity_vectors} and \(I\) as:
\begin{equation}
u_{1}=\sum_{z=x,y}\kappa_{z}zV(z^{2}),\qquad u_{2}=\sum_{z=x,y}\overline{\kappa_{z}}zV(z^{2}),\qquad I=\zeta V(\zeta^{2}).
\label{diff:polynomial_endpoint_vectors}
\end{equation}
Since \(U'(z)=EV(z^{2})\), where \(E\) is the diagonal matrix defined in \eqref{diff:matrix_E}, a shift in \(z=x,y\) gives:
\begin{equation}
\Delta_{h}u_{1}=\kappa_{z}\int_{0}^{h}EV((z+t)^{2})\,dt,\qquad \Delta_{h}u_{2}=\overline{\kappa_{z}}\int_{0}^{h}EV((z+t)^{2})\,dt.
\end{equation}
Consequently, the expansions of the generating functions take the form
\begin{align}
\mathcal{F}(\lambda;z+h) & =\mathcal{F}(\lambda)+\kappa_{z}\int_{0}^{h}\left\langle\ell_{EV((z+t)^{2})}R_{\lambda}\right\rangle_{H}\,dt+\bigO(h^{3}),\\
\mathcal{C}(\lambda;z+h) & =\mathcal{C}(\lambda)+\overline{\kappa_{z}}\int_{0}^{h}\left\langle\ell_{EV((z+t)^{2})}T_{\lambda}\right\rangle_{H}\,dt+\bigO(h^{3}).
\end{align}
The Grassmann integrals appearing on the right-hand sides are polynomials in \((z+t)^{2}\), since \(t\) appears only in the vector \(V((z+t)^{2})\). It is therefore convenient to introduce the polynomials:
\begin{equation}
\Phi_{\lambda}(s)=\left\langle\ell_{EV(s)}R_{\lambda}\right\rangle_{H},\qquad \Psi_{\lambda}(s)=\left\langle\ell_{EV(s)}T_{\lambda}\right\rangle_{H},
\label{diff:polynomial_Phi_Psi}
\end{equation}
both of degree at most \(n-1\) in \(s\). Since \(R_{\lambda}\) and \(T_{\lambda}\) are linear in the parameters \(\lambda=(\alpha,\beta)\), we have:
\begin{equation}
\begin{aligned}
\Phi_{\lambda}(s) & =\alpha\Phi_{(1,0)}(s)+\beta\Phi_{(0,1)}(s),\\
\Psi_{\lambda}(s) & =\alpha\Psi_{(1,0)}(s)+\beta\Psi_{(0,1)}(s).
\end{aligned}
\end{equation}
In terms of these polynomials, the expansions above become:
\begin{equation}
\begin{aligned}
\mathcal{F}(\lambda;z+h) & =\mathcal{F}(\lambda)+\kappa_{z}\int_{0}^{h}\Phi_{\lambda}((z+t)^{2})\,dt+\bigO(h^{3}),\\
\mathcal{C}(\lambda;z+h) & =\mathcal{C}(\lambda)+\overline{\kappa_{z}}\int_{0}^{h}\Psi_{\lambda}((z+t)^{2})\,dt+\bigO(h^{3}).
\end{aligned}
\label{gen:FC_expansion}
\end{equation}

The same polynomials also appear in the expansion of the finite displacement identities with respect to \(\zeta\). Indeed, using:
\begin{equation}
\Delta_{h}I=\int_{0}^{h}U'(\zeta+t)\,dt=\int_{0}^{h}EV((\zeta+t)^{2})\,dt
\end{equation}
in \eqref{gen:finite_displacement_FC_zeta}, we obtain:
\begin{equation}
\begin{aligned}
\mathcal{F}(\lambda;\zeta+h) & =\mathcal{F}(\lambda)+\int_{0}^{h}\Psi_{\lambda^{\sharp}}((\zeta+t)^{2})\,dt+\bigO(h^{3}),\\
\mathcal{C}(\lambda;\zeta+h) & =\mathcal{C}(\lambda)+\int_{0}^{h}\Phi_{\lambda^{\sharp}}((\zeta+t)^{2})\,dt+\bigO(h^{3}).
\end{aligned}
\label{gen:FC_expansion_zeta}
\end{equation}
Expanding the integrands in powers of \(t\) and comparing the coefficients of \(h\) and \(h^{2}\), we obtain the following differential identities.
\begin{lemma}
\label{lem:polynomial_derivatives}
The generating functions satisfy:
\begin{equation}
\begin{aligned}
\partial_{z}\mathcal{F}(\lambda) & =\kappa_{z}\Phi_{\lambda}(z^{2}), & \partial_{z}^{2}\mathcal{F}(\lambda) & =2z\kappa_{z}\Phi_{\lambda}'(z^{2}),\\
\partial_{z}\mathcal{C}(\lambda) & =\overline{\kappa_{z}}\Psi_{\lambda}(z^{2}), & \partial_{z}^{2}\mathcal{C}(\lambda) & =2z\overline{\kappa_{z}}\Psi_{\lambda}'(z^{2}).
\end{aligned}
\label{diff:polynomial_ordinary_derivatives}
\end{equation}
\begin{equation}
\begin{aligned}
\partial_{\zeta}\mathcal{F}(\lambda) & =\Psi_{\lambda^{\sharp}}(\zeta^{2}), & \partial_{\zeta}^{2}\mathcal{F}(\lambda) & =2\zeta\Psi_{\lambda^{\sharp}}'(\zeta^{2}),\\
\partial_{\zeta}\mathcal{C}(\lambda) & =\Phi_{\lambda^{\sharp}}(\zeta^{2}), & \partial_{\zeta}^{2}\mathcal{C}(\lambda) & =2\zeta\Phi_{\lambda^{\sharp}}'(\zeta^{2}).
\end{aligned}
\label{diff:polynomial_zeta_derivatives}
\end{equation}
Here the prime denotes differentiation with respect to the polynomial argument \(s\), with \(x,y,\zeta\) held fixed.
\end{lemma}
\noindent As a consequence we obtain:
\begin{corollary}
The action of the operator \(L_{z}\) defined in \eqref{bil:operator_Lz} on the generating functions is given by
\begin{equation}
\begin{aligned}
L_{z}\mathcal{F}(\lambda) & =z\kappa_{z}(\mathscr{T}\Phi_{\lambda})(z^{2}),\\
L_{z}\mathcal{C}(\lambda) & =z\overline{\kappa_{z}}(\mathscr{T}\Psi_{\lambda})(z^{2}),
\end{aligned}
\label{diff:polynomial_second_order_operator}
\end{equation}
where
\begin{equation}
\mathscr{T}=1+2(s-\zeta^{2})\partial_{s}.
\label{diff:polynomial_operator}
\end{equation}
\end{corollary}

\noindent Note that \(\mathscr{T}\) preserves the degree of polynomials.

Thus, the first- and second-order derivatives of the generating functions with respect to \(x,y,\zeta\) can be expressed through the polynomials \(\Phi_{\lambda},\Psi_{\lambda}\) and their derivatives evaluated at \(x^{2},y^{2},\zeta^{2}\). To obtain a closed system of differential equations for the generating functions, we need to express these polynomials in terms of the generating functions themselves. To this end, we introduce the linear functional:
\begin{equation}
\mathfrak{L}[P]=\sum_{z=x,y}c_{z}\int_{\zeta^{2}}^{z^{2}}P(s)\,ds.
\label{diff:polynomial_functional}
\end{equation}
Integration by parts with respect to the Grassmann variables in \eqref{diff:polynomial_Phi_Psi} gives the following identities.
\begin{proposition}
\label{prop:polynomial_integration}
For any polynomial \(P(s)\) of degree at most \(n-1\) and arbitrary parameters \(\lambda,\mu\), the polynomials \(\Phi_{\lambda},\Psi_{\mu}\) satisfy
\begin{equation}
\begin{aligned}
\mathfrak{L}[P\Phi_{\lambda}] & =\mathcal{F}(\lambda)\sum_{z=x,y}\overline{\kappa_{z}}zP(z^{2})-\zeta P(\zeta^{2})\mathcal{C}(\lambda^{\sharp}),\\
\mathfrak{L}[P\Psi_{\mu}] & =\mathcal{C}(\mu)\sum_{z=x,y}\kappa_{z}zP(z^{2})-\zeta P(\zeta^{2})\mathcal{F}(\mu^{\sharp}).
\end{aligned}
\label{diff:polynomial_scalar_identities}
\end{equation}
\end{proposition}

\noindent The proof is given in \ref{app:polynomial_integration}.

\section{Proof of the main theorem}
\label{sec:proof_main}

\subsection{First-order bilinear identities}

Using the definition of the Hirota derivative and the derivative formulas \eqref{diff:polynomial_ordinary_derivatives}, together with \(\overline{\kappa_{z}}=\varepsilon_{z}\kappa_{z}\), we obtain:
\begin{align}
&D_{z}\bigl[\mathcal{F}(\lambda)\cdot\mathcal{F}(\mu)-\varepsilon_{z}\mathcal{C}(\lambda)\cdot\mathcal{C}(\mu)\bigr]\notag\\
&\qquad=\kappa_{z}\Bigl\{\bigl[\Phi_{\lambda}(z^{2})\mathcal{F}(\mu)-\Phi_{\mu}(z^{2})\mathcal{F}(\lambda)\bigr]-\bigl[\Psi_{\lambda}(z^{2})\mathcal{C}(\mu)-\Psi_{\mu}(z^{2})\mathcal{C}(\lambda)\bigr]\Bigr\}.
\end{align}
The expression in braces is the value at \(s=z^{2}\) of the polynomial:
\begin{equation}
G_{\lambda,\mu}(s)=\bigl[\Phi_{\lambda}(s)\mathcal{F}(\mu)-\Phi_{\mu}(s)\mathcal{F}(\lambda)\bigr]-\bigl[\Psi_{\lambda}(s)\mathcal{C}(\mu)-\Psi_{\mu}(s)\mathcal{C}(\lambda)\bigr].
\end{equation}
It is therefore sufficient to show that \(G_{\lambda,\mu}(s)\) vanishes identically. Applying Proposition~\ref{prop:polynomial_integration} to each term in \(G_{\lambda,\mu}\), we obtain, for any polynomial \(P(s)\) of degree at most \(n-1\):
\begin{align}
\mathfrak{L}[PG_{\lambda,\mu}]
 & =-\zeta P(\zeta^{2})\bigl(\mathcal{C}(\lambda^{\sharp})\mathcal{F}(\mu)-\mathcal{C}(\mu^{\sharp})\mathcal{F}(\lambda)\notag\\
 & \qquad\qquad\qquad-\mathcal{F}(\lambda^{\sharp})\mathcal{C}(\mu)+\mathcal{F}(\mu^{\sharp})\mathcal{C}(\lambda)\bigr).
\end{align}
However, from \eqref{bil:parameter_identity} applied to \((\lambda,\mu^{\sharp})\) and \((\mu^{\sharp},\lambda)\), we have
\begin{align}
\mathcal{C}(\lambda^{\sharp})\mathcal{F}(\mu)-\mathcal{C}(\mu^{\sharp})\mathcal{F}(\lambda)
 & =\mathcal{F}(\lambda^{\sharp})\mathcal{C}(\mu)-\mathcal{F}(\mu^{\sharp})\mathcal{C}(\lambda)\notag\\
 & =(\alpha b-\beta a)(A\overline{A}-B\overline{B}).
\end{align}
Consequently,
\begin{equation}
\mathfrak{L}[PG_{\lambda,\mu}]=0
\label{proof:first_order_pairing}
\end{equation}
for every polynomial \(P(s)\) of degree at most \(n-1\).
Since \(G_{\lambda,\mu}\) is a polynomial of degree at most \(n-1\), we can choose \(P(s)=\overline{G_{\lambda,\mu}(s)}\) for real \(s\). Using the definition \eqref{diff:polynomial_functional} of \(\mathfrak{L}\), we obtain:
\begin{equation}
\sum_{z=x,y}c_{z}\int_{\zeta^{2}}^{z^{2}}|G_{\lambda,\mu}(s)|^{2}\,ds=0.
\end{equation}
For \(x,y>|\zeta|\), both integrals are nonnegative. Since \(c_{x}=p^{2}\), \(c_{y}=q^{2}\) and \(p^{2}+q^{2}=1\), it follows that
\begin{equation}
G_{\lambda,\mu}(s)=0.
\end{equation}
Since the coefficients of \(G_{\lambda,\mu}(s)\) are polynomial in \(x,y\), this identity extends to all real \(x,y\). Evaluating it at \(s=z^{2}\), we obtain:
\begin{equation}
D_{z}\bigl(\mathcal{F}(\lambda)\cdot\mathcal{F}(\mu)-\varepsilon_{z}\mathcal{C}(\lambda)\cdot\mathcal{C}(\mu)\bigr)=0,\qquad z=x,y,
\end{equation}
which proves \eqref{bil:master_first_order}.

\subsection{Second-order bilinear identities}

We now prove the identity \eqref{bil:second_order_equivalent}:
\begin{equation*}
(\mathcal{B}-\mathcal{E}_{xy})(\mathcal{F}(\lambda)\cdot\mathcal{C}(\mu))=\zeta\partial_{\zeta}\bigl(\mathcal{C}(\lambda^{\sharp})\mathcal{F}(\mu^{\sharp})\bigr).
\end{equation*}
Using \eqref{bil:B_minus_E} together with the polynomial representations \eqref{diff:polynomial_ordinary_derivatives} and \eqref{diff:polynomial_second_order_operator}, we obtain:
\begin{align}
&(\mathcal{B}-\mathcal{E}_{xy})(\mathcal{F}(\lambda)\cdot\mathcal{C}(\mu))\notag\\
&\quad=\sum_{z=x,y}\Bigl[z\kappa_{z}\mathcal{C}(\mu)(\mathscr{T}\Phi_{\lambda})(z^{2})+z\overline{\kappa_{z}}\mathcal{F}(\lambda)(\mathscr{T}\Psi_{\mu})(z^{2})-2c_{z}(z^{2}-\zeta^{2})\Phi_{\lambda}(z^{2})\Psi_{\mu}(z^{2})\Bigr].
\end{align}
Since \(\mathscr{T}\) preserves the degree of polynomials, we can apply the second and first identities of Proposition~\ref{prop:polynomial_integration} with \(P=\mathscr{T}\Phi_{\lambda}\) and \(P=\mathscr{T}\Psi_{\mu}\), respectively. Using \((\mathscr{T}P)(\zeta^{2})=P(\zeta^{2})\) and the derivative formulas \eqref{diff:polynomial_zeta_derivatives}, we obtain:\begin{align}
&(\mathcal{B}-\mathcal{E}_{xy})(\mathcal{F}(\lambda)\cdot\mathcal{C}(\mu))-\zeta\partial_{\zeta}\bigl(\mathcal{C}(\lambda^{\sharp})\mathcal{F}(\mu^{\sharp})\bigr)\notag\\
&\qquad=\mathfrak{L}\bigl[(\mathscr{T}\Phi_{\lambda})\Psi_{\mu}+\Phi_{\lambda}(\mathscr{T}\Psi_{\mu})\bigr]-2\sum_{z=x,y}c_{z}(z^{2}-\zeta^{2})\Phi_{\lambda}(z^{2})\Psi_{\mu}(z^{2}).
\label{diff:second_order_reduction}
\end{align}
It remains to show that the right-hand side vanishes. From the definition \eqref{diff:polynomial_operator} of \(\mathscr{T}\), we have:
\begin{equation}
(\mathscr{T}P)Q+P(\mathscr{T}Q)=2\partial_{s}\bigl((s-\zeta^{2})PQ\bigr).
\end{equation}
Thus:
\begin{align}
&\mathfrak{L}\bigl[(\mathscr{T}P)Q+P(\mathscr{T}Q)\bigr]\notag\\
&\qquad=2\sum_{z=x,y}c_{z}\int_{\zeta^{2}}^{z^{2}}\partial_{s}\bigl[(s-\zeta^{2})PQ\bigr]\,ds=2\sum_{z=x,y}c_{z}(z^{2}-\zeta^{2})P(z^{2})Q(z^{2}).
\label{diff:polynomial_ibp}
\end{align}
Setting \(P=\Phi_{\lambda}\) and \(Q=\Psi_{\mu}\) in this identity, the right-hand side of \eqref{diff:second_order_reduction} vanishes, and we find:
\begin{equation}
(\mathcal{B}-\mathcal{E}_{xy})(\mathcal{F}(\lambda)\cdot\mathcal{C}(\mu))=\zeta\partial_{\zeta}\bigl(\mathcal{C}(\lambda^{\sharp})\mathcal{F}(\mu^{\sharp})\bigr).
\label{diff:second_order_boundary}
\end{equation}
This proves \eqref{bil:second_order_equivalent} and hence \eqref{bil:master_second_order}.

\section{Conclusion}

In this paper, we have proved all four bilinear Ernst equations for arbitrary \(n\) directly from the Pfaffian representation obtained in \cite{Melikyan2026pf}. The proof does not rely on the original Yamazaki-Hori construction and shows that both the first- and second-order bilinear equations follow from the same polynomial integration identities.

The local lift criterion shows that the Ernst equation alone does not ensure the existence of a bilinear representative, while the compatibility condition from the first pair suffices on the nondegenerate patches considered here. For the Yamazaki-Hori family, the reduced Pfaffians provide an explicit choice of lift satisfying all four equations.

The exact generating identities \eqref{gen:exact_generating_identity} and \eqref{gen:exact_generating_identity_zeta} allow us to calculate Hirota derivatives of arbitrary order. A natural question is whether these identities can be used to derive higher-order bilinear equations satisfied by the Pfaffian solutions. Another direction is to investigate whether the polynomial space \(V_{n}\) used in the present construction can be replaced by more general function spaces while preserving the four bilinear equations. This may lead to nonpolynomial solutions of the Ernst equation. It would also be interesting to investigate whether the discrete family of Ernst potentials indexed by \(n\) admits a continuous extension. These questions will be addressed in future work.

\clearpage
\appendix
\section{Equivalent Pfaffian representations}
\label{app:pfaffian_correspondence}

Throughout this appendix, we set \(\zeta=1\).

We recall the original Pfaffian representation of the Yamazaki-Hori solutions obtained in \cite{Melikyan2026pf}:
\begin{equation}
\xi_{n}=\kappa_{n}\frac{Q_{n}}{P_{n}},\qquad
\kappa_{n}=
\begin{cases}
2n-1, & n\ \text{odd},\\
2(2n-1), & n\ \text{even}.
\end{cases}
\label{eq:ernst_original}
\end{equation}
The polynomials \(P_{n}\) and \(Q_{n}\) are Pfaffians of antisymmetric matrices, constructed as follows. Let
\begin{align}
 & \Gamma_{j}(z)=\frac{z^{2j-1}-z^{2j+1}}{2j-1},\qquad j=1,\ldots,n-1,\label{intro:Gammas}\\
 & F(z)=\frac{z^{2n-1}}{2n-1}.
\end{align}
The Pfaffian representation is based on the following antisymmetric matrix:
\begin{equation}
\omega_{ij}^{(s)}=\omega_{ij}-\frac{is}{2}\bigl(\Gamma_{i}(x)\Gamma_{j}(y)-\Gamma_{i}(y)\Gamma_{j}(x)\bigr),
\end{equation}
where \(s=q/p\) for \(p\ne 0\),
\begin{equation}
\omega_{ij}=\frac{1}{2}\int_{1}^{x} W(\Gamma_{i},\Gamma_{j})\,dz+\frac{s^{2}}{2}\int_{1}^{y} W(\Gamma_{i},\Gamma_{j})\,dz,
\end{equation}
and \(W(f,g)=fg'-f'g\).

Introducing the vectors \(\rho,\beta,\sigma\) and the scalar \(\gamma\):
\begin{align}
\rho_{j} & = \int_{1}^{x}\Gamma_{j}(z)F'(z)\,dz+s^{2}\int_{1}^{y}\Gamma_{j}(z)F'(z)\,dz,\\
\beta_{j} & = \Gamma_{j}(x)-is\Gamma_{j}(y),\\
\gamma & = F(x)-isF(y),\\
\sigma_{j} & = \frac{\gamma}{2}\overline{\beta}_{j}-\rho_{j},
\end{align}
the Pfaffian representation takes the following form:
\begin{equation}
\begin{array}{lll}
n=2m: &
P_{n}=p^{n-1}\pf
\begin{pmatrix}
\omega & \overline{\beta}\\
-\overline{\beta}^{T} & 0
\end{pmatrix}, &
Q_{n}=p^{n}\pf
\begin{pmatrix}
\omega^{(-s)} & \sigma\\
-\sigma^{T} & 0
\end{pmatrix}, \\[8pt]
n=2m+1: &
P_{n}=p^{n-1}\pf \omega^{(s)}, &
Q_{n}=p^{n}\pf
\begin{pmatrix}
\omega^{(s)} & \rho & \beta\\
-\rho^{T} & 0 & \gamma\\
-\beta^{T} & -\gamma & 0
\end{pmatrix}.
\end{array}
\end{equation}
The polynomials extend to \(p=0\) by polynomial continuation, as shown below.

The functions \(\Gamma_{1},\ldots,\Gamma_{n-1},F\) span the same polynomial space \(V_{n}\) defined in \eqref{bil:polynomial_space} as the monomials \eqref{bil:polynomial_basis} used in the main text. We now establish the precise normalization relating the two representations.

\begin{proposition}[Normalization in the original polynomial basis]
\label{prop:normalization}
The functions \(A,B\) defined in \eqref{bil:AB} satisfy:
\begin{equation}
A=(-1)^{n-1}c_{n}\kappa_{n}\overline{Q}_{n},\qquad B=c_{n}P_{n},
\label{intro:AB_PQ}
\end{equation}
where the normalization coefficient is
\begin{equation}
c_{n}=\left(\prod_{j=1}^{n-1}(2j-1)\right)
\begin{cases}
-(-2)^{(n-2)/2}, & n=2m,\\
(-2)^{(n-1)/2}, & n=2m+1.
\end{cases}
\label{eq:normalization_cn}
\end{equation}
The correspondence extends polynomially to \(p=0\).
\end{proposition}

\begin{proof}
Assume first that \(p\ne 0\). To establish \eqref{intro:AB_PQ}, introduce the constant transformation \(\Gamma(z)=T_{b}U(z)\), where \(\Gamma(z)=(\Gamma_{1}(z),\ldots,\Gamma_{n-1}(z),F(z))^{T}\). The nonzero elements of \(T_{b}\) are given by:
\begin{equation}
(T_{b})_{jj}=\frac{1}{2j-1},\qquad
(T_{b})_{j,j+1}=-\frac{1}{2j-1},
\end{equation}
with \(j=1,\ldots,n\) and \(j=1,\ldots,n-1\), respectively. Thus, we find:
\begin{equation}
\det T_{b}=\prod_{j=1}^{n}\frac{1}{2j-1}.
\end{equation}
Denote by \(e_{n}\) the last standard coordinate vector in \(\mathbb{R}^{n}\). Since \(\Gamma_{j}(1)=0\) for \(j=1,\ldots,n-1\), integration by parts gives:
\begin{equation}
\int_{1}^{z} W(\Gamma_{j},F)\,d\tau=2\int_{1}^{z}\Gamma_{j}(\tau)F'(\tau)\,d\tau-\Gamma_{j}(z)F(z).
\end{equation}
Using this relation in \eqref{bil:pairing_H}, we obtain:
\begin{equation}
\widetilde{H}:=T_{b}HT_{b}^{T}=p^{2}
\begin{pmatrix}
-2\omega^{(s)} & -2\rho+\beta\overline{\gamma}\\
2\rho^{T}-\overline{\gamma}\beta^{T} & 0
\end{pmatrix}.
\label{eq:H_transformed}
\end{equation}
Similarly:
\begin{equation}
\widetilde{r}:=T_{b}r=p
\begin{pmatrix}
\overline{\beta}\\
\overline{\gamma}
\end{pmatrix},\qquad
\widetilde{I}:=T_{b}I=\frac{e_{n}}{2n-1}.
\end{equation}
Hence, we obtain:
\begin{equation}
\overline{\widetilde{H}}=p^{2}
\begin{pmatrix}
-2\omega^{(-s)} & 2\sigma\\
-2\sigma^{T} & 0
\end{pmatrix}.
\end{equation}
Let \(\widetilde{A},\widetilde{B}\) denote the Pfaffians obtained from \eqref{bil:AB} by replacing \(H,r,I\) with \(\widetilde{H},\widetilde{r},\widetilde{I}\). Applying \eqref{gen:pfaffian_congruence} with \(T_{b}\) on the original block and the identity on any appended coordinates gives:
\begin{equation}
\widetilde{A}=(\det T_{b})A,\qquad
\widetilde{B}=(\det T_{b})B.
\label{eq:AB_transformed}
\end{equation}
To fix the normalization, set:
\begin{equation}
S=p^{2}\omega^{(s)},\qquad R=p^{2}\rho,\qquad b=p\beta,\qquad g=p\gamma,\qquad d=2n-1.
\end{equation}
Then:
\begin{equation}
\widetilde{H}=
\begin{pmatrix}
-2S & -2R+b\overline{g}\\
2R^{T}-\overline{g}b^{T} & 0
\end{pmatrix},\qquad
\widetilde{r}=
\begin{pmatrix}
\overline{b}\\
\overline{g}
\end{pmatrix},\qquad
\widetilde{I}=\frac{e_{n}}{d}.
\end{equation}
For odd \(n\), expanding \(\widetilde{B}\) along its last column using \eqref{gen:pfaffian_last_column} gives:
\begin{equation}
\widetilde{B}=\frac{1}{d}\operatorname{pf}(-2S)=\frac{(-2)^{(n-1)/2}}{d}P_{n}.
\end{equation}
By the border invariance \eqref{gen:pfaffian_border_invariance} and \(\overline{H}-H=r\wedge w\), we can replace \(\overline{\widetilde{H}}\) by \(\widetilde{H}\) in the Pfaffian bordered by \(\overline{\widetilde{r}}\). We therefore obtain:
\begin{align}
\overline{\widetilde{A}}
 & =\pf
\begin{pmatrix}
-2S & -2R+b\overline{g} & b\\
2R^{T}-\overline{g}b^{T} & 0 & g\\
-b^{T} & -g & 0
\end{pmatrix}\notag\\
 & =\pf
\begin{pmatrix}
-2S & -2R & b\\
2R^{T} & 0 & g\\
-b^{T} & -g & 0
\end{pmatrix}
=(-2)^{(n-1)/2}Q_{n}.
\end{align}
The second equality follows from \eqref{gen:pfaffian_border_invariance}, since the difference between the two antisymmetric blocks bordered by \((b^{T},g)^{T}\) is precisely \((-\overline{g}e_{n})\wedge(b^{T},g)^{T}\). To obtain the last equality, recall that:
\begin{equation}
Q_{n}=\pf
\begin{pmatrix}
S & R & b\\
-R^{T} & 0 & g\\
-b^{T} & -g & 0
\end{pmatrix}.
\end{equation}
Applying the identity \eqref{gen:pfaffian_congruence} with the diagonal matrix \(D=\diag(\alpha I_{n},\alpha^{-1})\), where \(\alpha^{2}=-2\), gives the required factor \(\det D=\alpha^{n-1}=(-2)^{(n-1)/2}\).

For even \(n\), expansion of \(\widetilde{B}\) along its last column using \eqref{gen:pfaffian_last_column} gives:
\begin{equation}
\widetilde{B}=-\frac{1}{d}\operatorname{pf}
\begin{pmatrix}
-2S & \overline{b}\\
-\overline{b}^{T} & 0
\end{pmatrix}
=-\frac{(-2)^{(n-2)/2}}{d}P_{n}.
\end{equation}
Here we have used the border invariance \eqref{gen:pfaffian_border_invariance}, which allows the real pairing \(\omega\) in the original representation of \(P_{n}\) to be replaced by \(\omega^{(s)}\), since \(\omega^{(s)}-\omega=\overline{\beta}\wedge\beta/4\) and the border is \(\overline{\beta}\). Similarly,
\begin{equation}
\overline{\widetilde{A}}=\operatorname{pf}\overline{\widetilde{H}}=\operatorname{pf}
\begin{pmatrix}
-2\overline{S} & 2p^{2}\sigma\\
-2p^{2}\sigma^{T} & 0
\end{pmatrix}
=2(-2)^{(n-2)/2}Q_{n}.
\end{equation}
The normalization factors follow from \eqref{gen:pfaffian_congruence} by using the diagonal matrices \(D_{P}=\diag(\alpha I_{n-1},\alpha^{-1})\) and \(D_{Q}=\diag(\alpha I_{n-1},2\alpha^{-1})\), respectively, where \(\alpha^{2}=-2\).

Combining these expressions with \eqref{eq:AB_transformed} establishes \eqref{intro:AB_PQ} for both parities, and hence the representation \eqref{bil:ernst_AB} of the Ernst potential. Since \(A,B\) are polynomials and the normalization factors are independent of \(p,q\), \eqref{intro:AB_PQ} extends to \(p=0\) by polynomial continuation.
\end{proof}

\clearpage
\section{Expansion of the deformation matrix}
\label{app:area_expansion}

The exact generating identities \eqref{gen:exact_generating_identity} and \eqref{gen:exact_generating_identity_zeta} involve the antisymmetric matrix \(\Omega(z,h)\) defined in \eqref{gen:universal_area}. To calculate the Hirota derivatives of arbitrary order, we derive its expansion in powers of the displacement parameter \(h\).

\begin{lemma}\label{gen:lem_area_series}
The matrix \(\Omega(z,h)\) admits the following expansion:
\begin{equation}
\Omega(z,h)=\sum_{1\leq j<i\leq 2n-1}\frac{i-j}{i+j}\frac{h^{i+j}}{i!j!}U^{(i)}(z)\wedge U^{(j)}(z),
\label{gen:area_series}
\end{equation}
where \(U^{(i)}(z)=\partial_{z}^{i}U(z)\).
\end{lemma}

\begin{proof}
Expanding both vectors in \eqref{gen:universal_area}, we find
\begin{align}
U'(z+t) & =\sum_{i=1}^{2n-1}\frac{t^{i-1}}{(i-1)!}U^{(i)}(z),\\
U(z+t)-U(z) & =\sum_{j=1}^{2n-1}\frac{t^{j}}{j!}U^{(j)}(z),
\end{align}
and integrating term by term, we obtain
\begin{equation}
\Omega(z,h)=\sum_{i,j=1}^{2n-1}\frac{i}{i+j}\frac{h^{i+j}}{i!j!}U^{(i)}(z)\wedge U^{(j)}(z).
\end{equation}
By antisymmetry of the wedge product, the terms with \(i=j\) vanish, while combining the terms with interchanged indices \(i,j\) gives \eqref{gen:area_series}.
\end{proof}

\begin{corollary}\label{gen:cor_area_order}
The first terms in the expansion of \(\Omega(z,h)\) are
\begin{align}
\Omega(z,h) & =\frac{h^{3}}{6}U''(z)\wedge U'(z)+\frac{h^{4}}{12}U^{(3)}(z)\wedge U'(z)\notag\\
 & \qquad+h^{5}\left(\frac{1}{40}U^{(4)}(z)\wedge U'(z)+\frac{1}{60}U^{(3)}(z)\wedge U''(z)\right)+\bigO(h^{6}).
\label{gen:area_expansion}
\end{align}
\end{corollary}

\clearpage
\section{Proof of the polynomial identities}
\label{app:polynomial_integration}

To prove Proposition~\ref{prop:polynomial_integration}, we need to relate the Grassmann integral representations \eqref{diff:polynomial_Phi_Psi} of \(\Phi_{\lambda}\) and \(\Psi_{\mu}\) to the Grassmann integral representations \eqref{gen:homogeneous_realization} of \(\mathcal{F}(\lambda)\) and \(\mathcal{C}(\mu)\). Since differentiation of the exponential \(e^{S_{H}}\) produces terms linear in \(\Theta\), we can obtain such relations by integration by parts with respect to the Grassmann variables. To this end, we calculate the derivatives of \(R_{\lambda}e^{S_{H}}\) and \(T_{\mu}e^{S_{H}}\). Recall from \eqref{gen:elementary_integrands} and \eqref{gen:grassmann_conjugation} that:
\begin{equation}
\begin{aligned}
\mathscr{U}_{0}e^{S_{H}} & =e^{S_{H}}, & \mathscr{U}_{1}e^{S_{H}} & =\ell_{r}e^{S_{H}},\\
\mathscr{V}_{0}e^{S_{H}} & =e^{S_{\overline{H}}}, & \mathscr{V}_{1}e^{S_{H}} & =\ell_{w}e^{S_{\overline{H}}}.
\end{aligned}
\end{equation}
Denoting by \(\partial_{\Theta}=(\partial_{\theta_{1}},\ldots,\partial_{\theta_{n}})^{T}\) the column vector of left Grassmann derivatives, and using the graded product rule \eqref{gen:graded_product_rule}, we obtain:
\begin{align}
\partial_{\Theta}e^{S_{H}}
 & =H\Theta e^{S_{H}}=\bigl[(H-wr^{T})\Theta+w\ell_{r}\bigr]e^{S_{H}},\\
\partial_{\Theta}\bigl(\ell_{r}e^{S_{H}}\bigr)
 & =\bigl[r+H\Theta\ell_{r}\bigr]e^{S_{H}}=\bigl[r+(H-wr^{T})\Theta\ell_{r}\bigr]e^{S_{H}}.
\end{align}
where in the second identity we have used \(\ell_{r}^{2}=0\). The corresponding derivatives of \(\mathscr{V}_{j}e^{S_{H}}\) follow by replacing \(H,r,w\) by \(\overline{H},w,r\), respectively. Since \(\overline{H}=H+r\wedge w=H+rw^{T}-wr^{T}\), we have:
\begin{equation}
H-wr^{T}=\overline{H}-rw^{T}.
\end{equation}
Thus, using the vectors \(u_{1},u_{2}\) defined in \eqref{gen:parity_vectors}, we can write:
\begin{equation}
\begin{aligned}
\partial_{\Theta}\bigl(\mathscr{U}_{\nu}e^{S_{H}}\bigr) & =\bigl[(H-wr^{T})\Theta\mathscr{U}_{\nu}+u_{2}\mathscr{U}_{1-\nu}\bigr]e^{S_{H}},\\
\partial_{\Theta}\bigl(\mathscr{V}_{1-\nu}e^{S_{H}}\bigr) & =\bigl[(H-wr^{T})\Theta\mathscr{V}_{1-\nu}+u_{2}\mathscr{V}_{\nu}\bigr]e^{S_{H}}.
\end{aligned}
\end{equation}
Using the definition of \(R_{\lambda}\) in \eqref{gen:complementary_integrands} and \(\partial_{\Theta}\chi=I\), we obtain:
\begin{align}
\partial_{\Theta}\bigl[R_{\lambda}e^{S_{H}}\bigr]
 & =-\alpha I\mathscr{U}_{\nu}e^{S_{H}}+\alpha\chi\partial_{\Theta}\bigl[\mathscr{U}_{\nu}e^{S_{H}}\bigr]+\beta\partial_{\Theta}\bigl[\mathscr{V}_{1-\nu}e^{S_{H}}\bigr]\notag\\
 & =\bigl[(H-wr^{T})\Theta R_{\lambda}+u_{2}P_{\lambda}-\alpha I\mathscr{U}_{\nu}\bigr]e^{S_{H}}.
\end{align}
Since \(\chi^{2}=0\), the definitions \eqref{gen:homogeneous_integrands} and \eqref{gen:complementary_integrands} give:
\begin{equation}
\alpha\mathscr{U}_{\nu}+\chi R_{\lambda}=Q_{\lambda^{\sharp}},
\end{equation}
and hence
\begin{equation}
-\alpha I\mathscr{U}_{\nu}=-IQ_{\lambda^{\sharp}}+II^{T}\Theta R_{\lambda}.
\end{equation}
Substituting this expression into the derivative of \(R_{\lambda}e^{S_{H}}\), and obtaining the corresponding derivative of \(T_{\mu}e^{S_{H}}\) by interchanging \(\mathscr{U}_{j}\) and \(\mathscr{V}_{j}\), \(u_{1}\) and \(u_{2}\), and replacing \(\lambda\) by \(\mu\), we find:
\begin{equation}
\begin{aligned}
\partial_{\Theta}\bigl[R_{\lambda}e^{S_{H}}\bigr] & =\bigl[(H-wr^{T}+II^{T})\Theta R_{\lambda}+u_{2}P_{\lambda}-IQ_{\lambda^{\sharp}}\bigr]e^{S_{H}},\\
\partial_{\Theta}\bigl[T_{\mu}e^{S_{H}}\bigr] & =\bigl[(H-wr^{T}+II^{T})\Theta T_{\mu}+u_{1}Q_{\mu}-IP_{\mu^{\sharp}}\bigr]e^{S_{H}}.
\end{aligned}
\label{diff:RT_derivatives}
\end{equation}
From \eqref{bil:vectors_r_w_I}, we have:
\begin{equation}
wr^{T}=p^{2}U(x)U(x)^{T}+q^{2}U(y)U(y)^{T}+ipq\,U(x)\wedge U(y).
\end{equation}
Substituting this expression into \eqref{bil:pairing_H}, and using \(p^{2}+q^{2}=1\) and \(I=U(\zeta)\), we obtain:
\begin{align}
H-wr^{T}+II^{T}
 & =\sum_{z=x,y}c_{z}\int_{\zeta}^{z}\left(U'(t)\wedge U(t)-\partial_{t}(U(t)U(t)^{T})\right)\,dt\notag\\
 & =-2\sum_{z=x,y}c_{z}\int_{\zeta}^{z}U(t)U'(t)^{T}\,dt.
\label{diff:X_integral}
\end{align}

Let \(P(s)\) be an arbitrary polynomial of degree at most \(n-1\). We can write \(P(s)=d^{T}V(s)\), where \(d\in\mathbb{C}^{n}\) is the vector of its coefficients. Multiplying \eqref{diff:X_integral} by \(d^{T}\) from the left and by \(\Theta\) from the right, and using \(U(t)=tV(t^{2})\) and \(U'(t)=EV(t^{2})\), we obtain:
\begin{align}
d^{T}(H-wr^{T}+II^{T})\Theta
 & =-2\sum_{z=x,y}c_{z}\int_{\zeta}^{z}tP(t^{2})\ell_{EV(t^{2})}\,dt\notag\\
 & =-\sum_{z=x,y}c_{z}\int_{\zeta^{2}}^{z^{2}}P(s)\ell_{EV(s)}\,ds\notag\\
 & =-\mathfrak{L}[P(s)\ell_{EV(s)}],
\end{align}
where we have changed the integration variable to \(s=t^{2}\). Similarly, using \eqref{diff:polynomial_endpoint_vectors}, we have:
\begin{equation}
d^{T}u_{1}=\sum_{z=x,y}\kappa_{z}zP(z^{2}),\qquad d^{T}u_{2}=\sum_{z=x,y}\overline{\kappa_{z}}zP(z^{2}),\qquad d^{T}I=\zeta P(\zeta^{2}).
\end{equation}

Multiplying the differentiation identities \eqref{diff:RT_derivatives} by \(d^{T}\) from the left and integrating over the Grassmann variables, we find:
\begin{equation}
\int d\Theta\,d^{T}\partial_{\Theta}(R_{\lambda}e^{S_{H}})=\int d\Theta\,d^{T}\partial_{\Theta}(T_{\mu}e^{S_{H}})=0,
\end{equation}
since Grassmann differentiation lowers the degree of each nonzero differentiated monomial by one, so neither integrand can contain the monomial \(\theta_{1}\cdots\theta_{n}\) selected by the Grassmann integral. Using the preceding expressions for \(d^{T}(H-wr^{T}+II^{T})\Theta\), \(d^{T}u_{1}\), \(d^{T}u_{2}\) and \(d^{T}I\), together with \eqref{diff:polynomial_Phi_Psi} and \eqref{gen:homogeneous_realization}, we obtain
\begin{equation}
\begin{aligned}
0 & =-\mathfrak{L}[P\Phi_{\lambda}]+\mathcal{F}(\lambda)\sum_{z=x,y}\overline{\kappa_{z}}zP(z^{2})-\zeta P(\zeta^{2})\mathcal{C}(\lambda^{\sharp}),\\
0 & =-\mathfrak{L}[P\Psi_{\mu}]+\mathcal{C}(\mu)\sum_{z=x,y}\kappa_{z}zP(z^{2})-\zeta P(\zeta^{2})\mathcal{F}(\mu^{\sharp}).
\end{aligned}
\end{equation}
This proves \eqref{diff:polynomial_scalar_identities}.

\clearpage
\bibliographystyle{elsarticle-num}
\bibliography{bilinear}
\end{document}